%% file: main.tex
\pdfoutput=1
\documentclass[acmsmall,screen,nonacm]{acmart}
\setcopyright{none}
\usepackage{tabularray}
\UseTblrLibrary{booktabs}
\usepackage{subcaption}
\usepackage[acronym]{glossaries}
\glsdisablehyper
\usepackage{cleveref}
\crefname{figure}{Figure}{Figures}
\Crefname{figure}{Figure}{Figures}
\crefname{table}{Table}{Tables}
\Crefname{table}{Table}{Tables}
\crefname{section}{Section}{Sections}
\Crefname{section}{Section}{Sections}
\crefname{equation}{Equation}{Equations}
\Crefname{equation}{Equation}{Equations}
\usepackage{siunitx}
\usepackage{xspace}

\DeclareSIUnit[quantity-product = ]\percent{\%}

\graphicspath{{figures/}}

\input{metadata}
\input{macros}

\input{generated/metrics}

\begin{document}

\title[\PaperShortTitle]{\PaperTitle}
\PaperAuthors

\begin{abstract}
Under a fixed power limit, operand values alter GPU throughput even at invariant instruction counts and L1 traffic.
Counter-based power models assign fixed per-event costs, missing bit-level switching and its power-cap frequency response.
\SysName{} extracts fused dot-product switching features from operand bitstreams, adds measured traffic and non-Tensor costs, and solves an isotonic voltage--frequency model.
Calibrated on synthetic workloads and evaluated at 1.5\,GHz, it achieves \MetricShuntRmseAmpere{}, \MetricShuntRmseAda{}, and \MetricShuntRmseBlackwell{}\,W held-out RMSE across RTX~3090~Ti, 4090, and 5090; offline round-to-nearest-even (RNE) gains \MetricSwRneTightLow{}--\MetricSwRneTightHigh{}\% at tight caps and cuts Qwen3.5-4B KL divergence 1.9--8.6$\times$ over truncation.
In a routed 45\,nm proxy (\MetricPnrQwenGlitchTot{}\% Layer-0 glitch share; \MetricPnrNzGlitchLow{}--\MetricPnrNzGlitchHigh{}\% across four non-zero-accumulator layers), dynamic comparison raises power \MetricPnrAfZeroCost{}\% losslessly ($q=0$) and \MetricPnrDynGateQwenSix{}\% at $q=6$.
Pre-rounding weights at $q=6$ cuts baseline power \MetricPnrRneSixPct{}\% at zero area cost; static gating (\MetricPnrStaticIcgArea{}\% area) saves a further \MetricPnrExtraIcgPct{}\% on dense Layer-0 and \MetricPnrSparseExtraIcgPct{}\% on 2:4 sparse traces, reducing raw-input power by 13.81\%.
Offline RNE with static gating projects \MetricFpMatchedAmpere{}\%, \MetricFpMatchedAda{}\%, and \MetricFpMatchedBlackwell{}\% matched-FP16 speedups (\MetricCodesignOfflineIcgFdpaLow{}--\MetricCodesignOfflineIcgFullHigh{}\% cross-format), while a shared column rounder (+0.83\% front-end, \MetricPnrColRneMSixteenArea{}\% with static gating) enables runtime switching.
\end{abstract}


\maketitle
\glsresetall

\input{sections/01-introduction}
\input{sections/02-background-motivation}
\input{sections/03-modeling-framework}
\input{sections/04-codesign}
\input{sections/05-methodology}
\input{sections/06-evaluation}
\input{sections/07-related-work}
\input{sections/08-conclusion}

\bibliographystyle{ACM-Reference-Format}
\bibliography{references}

\end{document}

%% file: metadata.tex
\newcommand{\PaperTitle}{%
  Shunt: Bit-Level Operand-Aware Power Modeling and Column-Shared Co-Design for GPU Tensor Cores%
}

\newcommand{\PaperShortTitle}{Shunt}

\newcommand{\PaperAuthors}{%
  \author{Yunxiang He}
  \authornote{Both authors contributed equally to this research.}
  \email{heyx2025@shanghaitech.edu.cn}
  \affiliation{%
    \institution{School of Information Science and Technology, ShanghaiTech University}
    \city{Shanghai}
    \postcode{201210}
    \country{China}
  }
  \author{Quanyu Chen}
  \authornotemark[1]
  \email{chenqy2026@shanghaitech.edu.cn}
  \affiliation{%
    \institution{School of Information Science and Technology, ShanghaiTech University}
    \city{Shanghai}
    \postcode{201210}
    \country{China}
  }
  \author{Xin Lou}
  \authornote{Corresponding author.}
  \email{louxin@shanghaitech.edu.cn}
  \affiliation{%
    \institution{School of Information Science and Technology, ShanghaiTech University}
    \city{Shanghai}
    \postcode{201210}
    \country{China}
  }
}

\newcommand{\PaperKeywords}{%
  GPU Tensor Cores, operand-dependent power, power-wall DVFS, fused dot-product array, glitch power, round-to-nearest-even, hardware--software co-design%
}

%% file: macros.tex
\newcommand{\SysName}{\textup{\textsc{Shunt}}\xspace}
\newcommand{\SysAnchor}{\textup{\textsc{Shunt}-Anchor}\xspace}
\newcommand{\SysBytes}{\textup{\textsc{Shunt}-Bytes}\xspace}

\newcommand{\Ent}{e_{\mathrm{nt}}}
\newcommand{\Fstatic}{f_{\mathrm{static}}}

\newacronym{gpu}{GPU}{graphics processing unit}
\newacronym{sm}{SM}{streaming multiprocessor}
\newacronym{cta}{CTA}{cooperative thread array}
\newacronym{fdpa}{FDPA}{fused dot-product array}
\newacronym{fma}{FMA}{fused multiply-add}
\newacronym{csa}{CSA}{carry-save adder}
\newacronym{gemm}{GEMM}{general matrix multiplication}
\newacronym{wmma}{WMMA}{warp matrix multiply-accumulate}
\newacronym{dvfs}{DVFS}{dynamic voltage and frequency scaling}
\newacronym{tdp}{TDP}{thermal design power}
\newacronym{ncu}{NCU}{NVIDIA Nsight Compute}
\newacronym{nvml}{NVML}{NVIDIA Management Library}
\newacronym{smem}{SMEM}{shared memory}
\newacronym{dram}{DRAM}{dynamic random-access memory}
\newacronym{hbm}{HBM}{high-bandwidth memory}
\newacronym{noc}{NoC}{network-on-chip}
\newacronym{rne}{RNE}{round-to-nearest-even}
\newacronym{rtz}{RTZ}{round-toward-zero}
\newacronym{ulp}{ULP}{unit in the last place}
\newacronym{icg}{ICG}{integrated clock gating}
\newacronym{rtl}{RTL}{register-transfer level}
\newacronym{cts}{CTS}{clock-tree synthesis}
\newacronym{spef}{SPEF}{Standard Parasitic Exchange Format}
\newacronym{sdf}{SDF}{standard delay format}
\newacronym{drc}{DRC}{design rule check}
\newacronym{lut}{LUT}{lookup table}
\newacronym{llm}{LLM}{large language model}
\newacronym{moe}{MoE}{mixture-of-experts}
\newacronym{ppl}{PPL}{perplexity}
\newacronym{kl}{KL}{Kullback--Leibler}
\newacronym{mlp}{MLP}{multilayer perceptron}
\newacronym{nnls}{NNLS}{non-negative least squares}
\newacronym{rmse}{RMSE}{root-mean-square error}
\newacronym{mape}{MAPE}{mean absolute percentage error}
\newacronym{ppa}{PPA}{power, performance, and area}
\newacronym{eda}{EDA}{electronic design automation}

%% file: generated/metrics.tex
\newcommand{\MetricPowerCapWindowsTotal}{1,008}

\newcommand{\MetricLayerOneOutputs}{66,048}
\newcommand{\MetricLayerOneOrigMismatch}{2,730}

\newcommand{\MetricQwenTokens}{32,768}
\newcommand{\MetricQwenEvalTargets}{32,704}
\newcommand{\MetricQwenFlopMlpPct}{55.53}

\newcommand{\MetricCalibArithAmpere}{107}

\newcommand{\MetricCalibArithAda}{143}

\newcommand{\MetricCalibArithBlackwell}{143}

\newcommand{\MetricProbeFpTrimSixLockW}{12.05}

\newcommand{\MetricShuntRmseAmpere}{19.36}

\newcommand{\MetricCounterRmseAmpere}{10.04}
\newcommand{\MetricEntAmpere}{641.0}

\newcommand{\MetricOldRmseAda}{22.70}
\newcommand{\MetricShuntRmseAda}{10.53}
\newcommand{\MetricShuntMapeAda}{5.63}
\newcommand{\MetricShuntBiasAda}{+5.73}
\newcommand{\MetricAnchorRmseAda}{1.76}
\newcommand{\MetricCounterRmseAda}{13.37}

\newcommand{\MetricShuntBiasBlackwellFp}{+8.94}
\newcommand{\MetricShuntBiasBlackwellBf}{-6.24}

\newcommand{\MetricShuntRmseBlackwell}{16.23}
\newcommand{\MetricShuntMapeBlackwell}{7.03}
\newcommand{\MetricShuntBiasBlackwell}{+1.35}

\newcommand{\MetricSwRneTightAmpere}{3.66}

\newcommand{\MetricShuntRneErrAmpere}{-1.07}

\newcommand{\MetricSwRneTightAda}{3.65}
\newcommand{\MetricSwRneDefAda}{0.04}

\newcommand{\MetricShuntZeroErrAda}{+6.37}
\newcommand{\MetricAnchorZeroErrAda}{+0.51}
\newcommand{\MetricSwRneTightBlackwell}{1.58}

\newcommand{\MetricSwRneTightLow}{1.58}
\newcommand{\MetricSwRneTightHigh}{3.66}
\newcommand{\MetricSwZeroTightLow}{18.00}
\newcommand{\MetricSwZeroTightHigh}{38.69}
\newcommand{\MetricSwRneMaxTightErr}{1.07}
\newcommand{\MetricSwRneMaxAllErr}{1.81}

\newcommand{\MetricPnrQwenGlitchTot}{41.95}
\newcommand{\MetricPnrQwenGlitchAct}{43.35}
\newcommand{\MetricPnrQwenLeakageMw}{0.801}
\newcommand{\MetricPnrStaticIcgArea}{+0.99}

\newcommand{\MetricPnrStaticIcgQwenSix}{-13.81}
\newcommand{\MetricPnrStaticIcgSparseSix}{-22.00}
\newcommand{\MetricPnrDynGateArea}{+4.86}
\newcommand{\MetricPnrDynGateQwenSix}{+13.83}
\newcommand{\MetricPnrPerChRneArea}{+9.16}

\newcommand{\MetricPnrColRneFmax}{639.50}
\newcommand{\MetricPnrColRneExhaustive}{524,288}
\newcommand{\MetricPnrColRneMSixteenArea}{+1.82}

\newcommand{\MetricPnrColRneMSixteenQwenSix}{-13.73}
\newcommand{\MetricPnrColRneMSixteenSparseSix}{-22.14}

\newcommand{\MetricPnrColRneMFourQwenSix}{-12.28}

\newcommand{\MetricQwenBfAbRneFourDeltaPpl}{+0.0767}
\newcommand{\MetricQwenBfAbCutFourDeltaPpl}{+0.7049}

\newcommand{\MetricQwenFpMixRneTopOne}{98.749}

\newcommand{\MetricQwenFpMixKlRatio}{8.60}

\newcommand{\MetricCodesignOfflineIcgFdpaLow}{1.82}

\newcommand{\MetricCodesignOfflineIcgFullHigh}{7.63}
\newcommand{\MetricCodesignOfflineIcgEnergyFdpaLow}{2.38}

\newcommand{\MetricCodesignOfflineIcgEnergyFullHigh}{6.34}

\newcommand{\MetricCodesignOfflineIcgAmpereFdpa}{2.33}
\newcommand{\MetricCodesignOfflineIcgAmpereFull}{3.66}
\newcommand{\MetricCodesignOfflineIcgAnchorAmpereFdpa}{1.96}
\newcommand{\MetricCodesignOfflineIcgAnchorAmpereFull}{3.27}
\newcommand{\MetricCodesignOfflineIcgAdaFdpa}{4.85}
\newcommand{\MetricCodesignOfflineIcgAdaFull}{7.63}
\newcommand{\MetricCodesignOfflineIcgAnchorAdaFdpa}{4.95}
\newcommand{\MetricCodesignOfflineIcgAnchorAdaFull}{7.75}
\newcommand{\MetricCodesignOfflineIcgBlackwellFdpa}{1.82}
\newcommand{\MetricCodesignOfflineIcgBlackwellFull}{3.18}
\newcommand{\MetricCodesignOfflineIcgAnchorBlackwellFdpa}{1.88}
\newcommand{\MetricCodesignOfflineIcgAnchorBlackwellFull}{3.27}
\newcommand{\MetricAdaLeakLowFdpa}{3.13}
\newcommand{\MetricAdaLeakLowFull}{5.06}
\newcommand{\MetricAdaLeakHighFdpa}{3.04}
\newcommand{\MetricAdaLeakHighFull}{4.96}
\newcommand{\MetricPnrGateIcgCombDelta}{0.114}
\newcommand{\MetricPnrGateIcgClockDelta}{0.049}
\newcommand{\MetricPnrGateIcgSeqDelta}{-0.016}
\newcommand{\MetricPnrGateIcgTotalDelta}{0.147}
\newcommand{\MetricBlackwellAllRne}{1.44}
\newcommand{\MetricBlackwellPairedRne}{1.38}
\newcommand{\MetricAmpereFreqRmse}{396.0}

\newcommand{\MetricAmpereThroughputMape}{29.80}
\newcommand{\MetricAmpereRawUtil}{1.254}

\newcommand{\MetricCounterEntAmpere}{2,858.2}
\newcommand{\MetricBlindRneTightAda}{3.45}
\newcommand{\MetricAnchorRneTightAda}{3.55}

\newcommand{\MetricQwenFpFullBaseline}{12.2822}
\newcommand{\MetricQwenFpAbBaseline}{12.2817}
\newcommand{\MetricQwenBfFullBaseline}{12.2810}
\newcommand{\MetricQwenBfAbBaseline}{12.2858}

\newcommand{\MetricRtlSubnormal}{17,914,123}
\newcommand{\MetricRtlNegativeZero}{4,372}

\newcommand{\MetricRtlElements}{3,569,090,560}

\newcommand{\MetricRtlFrontMixedDeltaPpl}{+0.011648}

\newcommand{\MetricRtlCombinedMixedDeltaPpl}{+0.011780}

\newcommand{\MetricPnrRneFourMw}{1.52}
\newcommand{\MetricPnrRneFourPct}{6.14}
\newcommand{\MetricPnrRneSixMw}{3.36}
\newcommand{\MetricPnrRneSixPct}{13.59}
\newcommand{\MetricPnrExtraIcgMw}{0.15}
\newcommand{\MetricPnrExtraIcgPct}{0.72}
\newcommand{\MetricPnrSparseExtraIcgMw}{1.16}
\newcommand{\MetricPnrSparseExtraIcgPct}{5.28}
\newcommand{\MetricPnrRawMw}{24.74}
\newcommand{\MetricPnrFedMw}{21.38}
\newcommand{\MetricPnrFedIcgMw}{21.23}
\newcommand{\MetricPnrFrontPhase}{0.5}
\newcommand{\MetricPnrFrontSixMw}{1.9037}

\newcommand{\MetricPnrAfZeroLtwo}{0}
\newcommand{\MetricPnrAfZeroChanged}{0/509}
\newcommand{\MetricPnrAfSixLtwo}{$4.64\times 10^{-8}$}
\newcommand{\MetricPnrAfSixChanged}{10/509}
\newcommand{\MetricPnrStaticSixLtwo}{0.0236}
\newcommand{\MetricPnrStaticSixChanged}{509/509}
\newcommand{\MetricPnrRneSixLtwo}{0.0144}

\newcommand{\MetricPnrAfZeroCost}{+9.74}
\newcommand{\MetricPnrNzGlitchLow}{37.32}
\newcommand{\MetricPnrNzGlitchHigh}{38.18}
\newcommand{\MetricPnrNzRneLow}{-12.48}
\newcommand{\MetricPnrNzRneHigh}{-13.21}
\newcommand{\MetricPnrNzOfflineLow}{-13.72}
\newcommand{\MetricPnrNzOfflineHigh}{-14.34}
\newcommand{\MetricPnrNzExtraIcgPpLow}{+0.92}
\newcommand{\MetricPnrNzExtraIcgPpHigh}{+1.42}

\newcommand{\MetricPnrNzRawIcgLow}{-13.02}
\newcommand{\MetricPnrNzRawIcgHigh}{-13.61}
\newcommand{\MetricPnrNzAfZeroLow}{+2.03}
\newcommand{\MetricPnrNzAfZeroHigh}{+3.63}
\newcommand{\MetricPnrNzAfSixLow}{+3.07}
\newcommand{\MetricPnrNzAfSixHigh}{+5.53}
\newcommand{\MetricPnrNzLayers}{4}
\newcommand{\MetricPnrNzFraction}{100}
\newcommand{\MetricPnrSteadyLayers}{2}
\newcommand{\MetricPnrSteadyStart}{35}
\newcommand{\MetricPnrSteadyBound}{0.03}

\newcommand{\MetricProjRmseAmpere}{1.35}
\newcommand{\MetricProjMaeAmpere}{0.99}
\newcommand{\MetricProjHitsAmpere}{31/40}

\newcommand{\MetricProjTightRmseAmpere}{1.99}
\newcommand{\MetricProjTightMaeAmpere}{1.56}
\newcommand{\MetricProjTightHitsAmpere}{7/8}

\newcommand{\MetricAmpereNegativeMeasured}{-0.25}
\newcommand{\MetricAmpereNegativeShunt}{+3.19}
\newcommand{\MetricFpMatchedAmpere}{2.65--4.42}
\newcommand{\MetricNoBfBusAmpere}{2.33--3.47}
\newcommand{\MetricMOneRmseAda}{9.37}
\newcommand{\MetricMOneTightErrorAda}{1.44}
\newcommand{\MetricFullTightErrorAda}{0.20}
\newcommand{\MetricMOneErrorRatioAda}{7.1}
\newcommand{\MetricProjRmseAda}{0.95}
\newcommand{\MetricProjMaeAda}{0.77}
\newcommand{\MetricProjHitsAda}{33/40}

\newcommand{\MetricProjTightRmseAda}{1.33}
\newcommand{\MetricProjTightMaeAda}{1.18}
\newcommand{\MetricProjTightHitsAda}{8/8}

\newcommand{\MetricRneFixedAda}{3.45}
\newcommand{\MetricRneIndependentAda}{3.45}
\newcommand{\MetricFpMatchedAda}{4.97--7.67}
\newcommand{\MetricNoBfBusAda}{4.37--7.20}
\newcommand{\MetricMOneRmseBlackwell}{13.38}
\newcommand{\MetricMOneTightErrorBlackwell}{0.74}
\newcommand{\MetricFullTightErrorBlackwell}{0.20}
\newcommand{\MetricMOneErrorRatioBlackwell}{3.7}
\newcommand{\MetricProjRmseBlackwell}{0.71}
\newcommand{\MetricProjMaeBlackwell}{0.56}
\newcommand{\MetricProjHitsBlackwell}{32/32}

\newcommand{\MetricProjTightRmseBlackwell}{0.55}
\newcommand{\MetricProjTightMaeBlackwell}{0.45}
\newcommand{\MetricProjTightHitsBlackwell}{8/8}

\newcommand{\MetricRneFixedBlackwell}{1.14}
\newcommand{\MetricRneIndependentBlackwell}{1.38}
\newcommand{\MetricDenseDownMeasured}{+1.69}
\newcommand{\MetricDenseDownCounter}{+1.51}
\newcommand{\MetricDenseDownShunt}{+2.69}
\newcommand{\MetricFpMatchedBlackwell}{2.21--3.37}
\newcommand{\MetricNoBfBusBlackwell}{1.56--2.86}

%% file: sections/01-introduction.tex
\section{Introduction}
\label{sec:intro}

Consider two dense \gls{gemm} kernels that execute the same binary, issue identical instructions, and transfer the same nominal tensor bytes: one uses original weights, while the other clears a few low mantissa bits before loading them into memory.
Because fewer bit transitions reduce energy per cycle, a \gls{gpu} operating at a binding board power limit can spend the reclaimed headroom on extra clock cycles and sustain higher throughput.

This response directly governs compute-bound Transformer projections in \gls{llm} training and prefill.
Event-based power models assign fixed costs to instructions and \gls{dram} or cache transactions~\cite{Kandiah2021,Zhang2026,Lee2026}, and frequency models convert those costs into performance under a power cap or \gls{tdp} limit~\cite{Liu2026}.
Neither instruction counts nor nominal byte totals identify which bits toggle inside a multiplier or across a memory bus.
Although prior measurements link input entropy to power and clock shifts~\cite{Bhalachandra2022,Gregersen2024,Anthony2026}, predicting the speedup from a specific weight transformation requires both the bit-level switching delta and the local slope of board power versus frequency.

\begin{figure}[t]
  \centering
  \includegraphics[width=\linewidth]{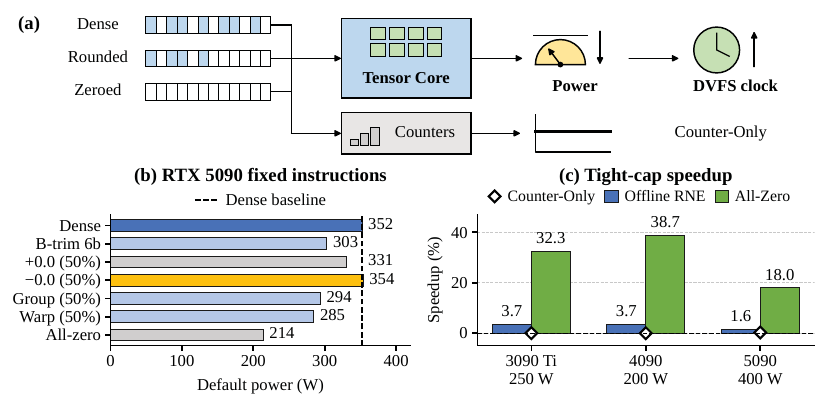}
  \caption{Operand bits affect board power at fixed instruction count: (a)~invariant counters hide operand-driven frequency shifts, (b)~RTX~5090 board power varies across encodings relative to the 352\,W dense baseline, and (c)~Counter-Only misses tight-cap software \acrshort{rne} gains across three generations.}
  \Description{Three-panel motivation figure contrasting operand bit patterns against invariant performance counters and real-silicon DVFS frequency shifts, plotting RTX 5090 fixed-instruction board power across operand encodings, and comparing Counter-Only, offline RNE, and all-zero tight-cap speedups across RTX 3090 Ti, RTX 4090, and RTX 5090.}
  \label{fig:motivation}
\end{figure}

\Cref{fig:motivation} exposes this blind spot on commercial silicon, comparing each operand encoding against the 352\,W dense baseline on RTX~5090 in panel~(b).
Even flipping the sign bits of zero operands changes board power, whereas clearing low mantissa bits leaves tensor dimensions and multiply counts intact.
When we collected independent \gls{ncu} profiles before and after offline \gls{rne} rounding on RTX~4090 and RTX~5090, L1 cache traffic and non-Tensor warp instructions remained invariant.
Even with separate per-variant memory counters, Counter-Only predicts a median speedup of 0.28\% across the eight matched projections (24 paired runs) at 400\,W on RTX~5090, falling 82.4\% below the measured paired median of \MetricSwRneTightBlackwell{}\%.

To close this gap, \SysName{} estimates switching activity inside a \gls{fdpa} from the grouping and alignment rules observed in numerical probes, combines that arithmetic estimate with stream-specific memory-bus activity, and solves for the highest feasible frequency under a board cap.
Calibrated solely on synthetic microbenchmarks, the framework evaluates held-out projections from their operands, counters, and 1.5\,GHz reference throughput, separating absolute watt offsets from paired sensitivity so a constant bias does not obscure relative gains.
At a locked 1.5\,GHz clock, blind held-out \gls{rmse} reaches \MetricShuntRmseAda{}\,W on RTX~4090 and \MetricShuntRmseBlackwell{}\,W on RTX~5090 (\MetricShuntRmseAmpere{}\,W on RTX~3090~Ti), while tight-cap paired median speedup errors stay within \MetricSwRneMaxTightErr{} percentage points across all three generations.

These measurements also establish an architectural rule for hardware--software co-design.
Commercial instructions offer no explicit control over low mantissa datapaths, yet delay-induced switching accounts for \SI{\MetricPnrQwenGlitchTot}{\percent} of dense baseline power in our routed 45\,nm proxy.
In this proxy implementation, evaluating operand magnitudes every cycle with a dynamic comparator increases total power under delay-induced glitches, whereas a kernel-static precision setting lets offline pre-rounding deliver most (95.6\%) of the observed dense array power reduction at zero area cost while lightweight static clock gating captures residual and sparse savings.
Because only rounding before transfer alters bits carried over the memory interface, we account separately for bus savings and arithmetic-array savings when comparing fixed-weight offline rounding against a column-shared runtime rounder.
In summary, we make four contributions:
\begin{itemize}
\item \textbf{Operand-to-frequency modeling:} We map probed \acrshort{fdpa} alignment rules and register switching features into a three-layer power and isotonic power-wall model calibrated purely on synthetic workloads across three \acrshort{gpu} generations.
\item \textbf{Cross-generation validation of bit-level power-wall response:} We decouple absolute watt offsets from paired sensitivity on held-out Transformer projections, showing that \SysName{} tracks tight-cap software \acrshort{rne} speedups where Counter-Only misses 82.4\% of the measured paired median gain across the eight matched projections at 400\,W on RTX~5090.
\item \textbf{Post-route glitch and gating attribution:} Using routed 45\,nm proxy implementations under conditional cell and interconnect delays, we show that per-cycle dynamic comparison increases total power in this pipeline under delay-induced switching and separate pure pre-rounding savings from incremental static clock gating on dense, non-zero-accumulator, and 2:4 sparse traces.
\item \textbf{Format-preserving co-design and quality closure:} We verify bit-exact FP16 rounder semantics on full-network Qwen3.5-4B language quality and project conditional tight-cap speedups for both fixed-weight offline rounding and column-shared runtime precision control.
\end{itemize}

%% file: sections/02-background-motivation.tex
\section{Background and Motivation}
\label{sec:background}

\subsection{Tensor Core Fused Dot-Product Array Architecture}
\label{sec:background-fdpa}

Within each \gls{sm}, a warp issues a matrix multiply-accumulate instruction for $D=AB+C$, computing each output tile through a sequence of fused dot products.
Inside a single fusion group, $L$ products and the incoming accumulator share a common alignment exponent, so a product that would underflow in isolation can still contribute if its bits survive alignment while a nonzero product can vanish when another term sets a much larger exponent.
The reduction retains an effective significand width $F$ before final rounding, which determines both which low bits affect the next accumulator value and which bits still toggle earlier in the hardware pipeline.

\begin{figure}[tbp]
  \centering
  \includegraphics[width=\linewidth]{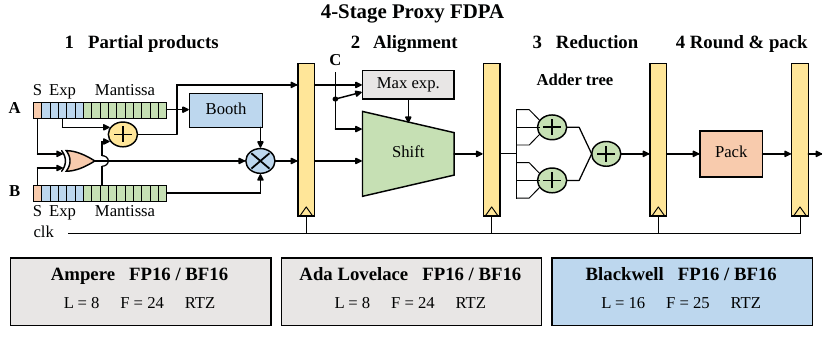}
  \caption{Four-stage proxy \acrshort{fdpa} decomposition and probed FP16/BF16 fusion parameters ($L$, $F$, and \acrshort{rtz} rounding); the routed 45\,nm \acrshort{rtl} combines alignment shifting and the adder tree in stage~3.}
  \Description{Four-stage block diagram of a proxy Tensor Core fused dot-product array titled 4-Stage Proxy FDPA showing Stage 1 sign-XOR and operand A Booth recoding with operand B partial-product selection, Stage 2 max-exponent and shift alignment receiving both the L products and accumulator C, Stage 3 adder tree reduction, Stage 4 round and pack, and verified Ampere, Ada Lovelace, and Blackwell FP16 and BF16 L, F, and RTZ parameters.}
  \label{fig:fdpa-arch}
\end{figure}

\Cref{fig:fdpa-arch} decomposes this proxy unit into four functional stages: decoding and subnormal normalization paired with radix-4 Booth recoding of $A$, parallel sign XOR, and partial-product selection from $B$; significand alignment to the maximum exponent among the accumulator and the unnormalized product sums $e_{a,i}+e_{b,i}$; reduction through an adder tree; and final rounding and packing.
In our routed 45\,nm \gls{rtl}, stage~1 registers operands and alignment distances, stage~2 registers per-lane Booth products, stage~3 combines shifting with the adder expression tree, and stage~4 registers the packed FP32 output.

\input{tables/tab_platforms}

Discriminating input pairs reveal the fusion parameters in \cref{tab:platforms} through changes in the rounded numerical output~\cite{Xie2026,Yu2026,Yu2026Code,Khattak2026}.
For FP16 and BF16 with FP32 accumulation, Ampere and Ada Lovelace use $(L,F)=(8,24)$ whereas Blackwell widens the group to $(16,25)$ with \gls{rtz} rounding, meaning one outlying exponent can displace twice as many neighboring products.
Because these probes constrain numerical semantics alone, the Booth recoder, sign path, adder tree, and register boundaries in \cref{fig:fdpa-arch} represent design choices for our 45\,nm proxy rather than claims about commercial netlists.

\subsection{Power-Cap DVFS Coupling and Workload Scope}
\label{sec:background-dvfs}

For operands $X$ and a fixed instruction schedule, a first-order approximation to board power demand is
\begin{equation}
  P(f, X) = P_{\mathrm{static}}(f) + C_{\mathrm{eff}}(X)\, V(f)^2 f,
  \label{eq:cmos-power}
\end{equation}
where $C_{\mathrm{eff}}(X)$ aggregates switched capacitance across arithmetic units and data movement.
At a locked frequency, lowering $C_{\mathrm{eff}}(X)$ cuts power directly, whereas under a binding power cap \gls{dvfs} converts that headroom into a higher operating frequency.
Because supply voltage generally rises alongside frequency, a given percentage reduction in switched capacitance yields a smaller percentage gain in clock rate.

A higher clock translates into higher throughput only while the kernel can issue additional compute work rather than stalling on a boost limit or off-chip bandwidth.
Large training and prefill matrix multiplications satisfy both conditions under power caps, whereas small-batch decoding typically saturates memory bandwidth well below the board power limit~\cite{Ma2026}.
Our evaluation therefore targets dense projections and tracks both the power cap and the memory-bandwidth ceiling simultaneously.

\subsection{Microarchitectural Switching Anatomy}
\label{sec:background-motivation}

\begin{figure}[t]
  \centering
  \includegraphics[width=\linewidth]{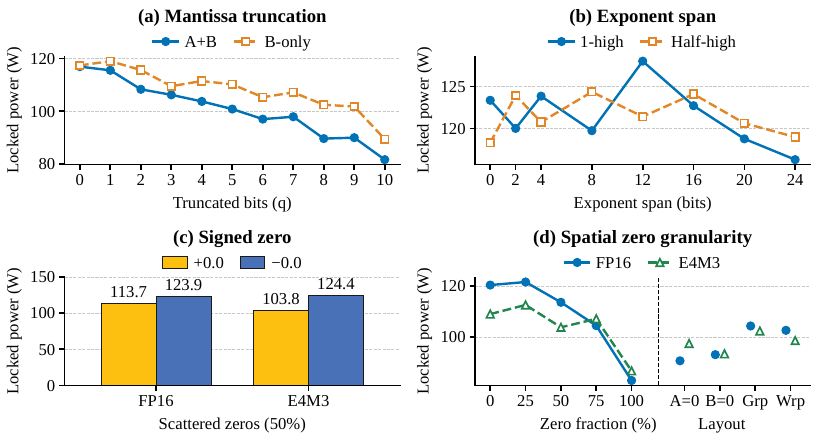}
  \caption{RTX~5090 register probes at 1,492\,MHz sweeping (a)~mantissa truncation on $B$ or $A+B$, (b)~exponent span with one (\texttt{1-high}) or half (\texttt{Half-high}) of the lanes elevated, (c)~scattered signed zeros, and (d)~scattered zero fractions beside all-zero single-operand (\texttt{A=0}, \texttt{B=0}), group-aligned (\texttt{Grp}), and warp-aligned (\texttt{Wrp}) layouts at 50\% input sparsity.}
  \Description{Four-panel locked-clock 1492 MHz RTX 5090 register-probe figure showing mantissa trimming curves for A plus B versus B-only inputs, non-monotonic exponent-alignment span sweeps for 1-high and Half-high lanes, plus-zero versus minus-zero power jumps in FP16 and FP8-E4M3, and continuous scattered zero sweeps beside single-operand all-zero controls A=0 and B=0 and 50-percent-input-zero grouped Grp and warp Wrp layouts.}
  \label{fig:microbench}
\end{figure}

To isolate arithmetic switching from off-chip memory traffic, we lock the RTX~5090 graphics clock at 1,492\,MHz and repeat a register-resident instruction stream.
Each sweep in \cref{fig:microbench} varies input encoding or zero placement while holding instruction counts fixed.

\paragraph{Mantissa and exponent.}
Clearing six low FP16 mantissa bits lowers locked board power by \SI{\MetricProbeFpTrimSixLockW}{\watt} when applied to $B$ alone and by 19.89\,W when applied to both $A$ and $B$, consistent with both operands contributing substantially to arithmetic switching (an $A$-only trim probe was not collected).
In panel~(b), elevating either a single lane (\texttt{1-high}) or half of the lanes (\texttt{Half-high}) across an expanding exponent span produces a non-monotonic power response, consistent with a reduction datapath in which moderate shifts redistribute active alignment columns while wider spans shift small products outside the alignment window.

\paragraph{Sign and placement.}
Replacing scattered positive zeros with negative zeros in panel~(c) leaves every mathematical product unchanged yet raises locked power in both FP16 (+10.2\,W) and FP8-E4M3 (+20.6\,W), consistent with a sign path that toggles independently of magnitude.
In panel~(d), comparing all-zero single-operand controls (\texttt{A=0}, \texttt{B=0}) and 50\% input-sparsity layouts shows that group-aligned (\texttt{Grp}) and warp-aligned (\texttt{Wrp}) zeros draw less power than uniformly scattered zeros even though independent scattering generates more zero products ($1-(1-0.5)^2=75\%$ versus $50\%$ for aligned groups).
Because an aligned layout creates completely idle fusion groups that a shared reduction path can suppress together, the observed ordering supports tracking group and warp occupancy in a power predictor without identifying the underlying physical gating circuit.

Together, these probes establish three modeling requirements: a bit-aware predictor must represent both multiplier operands, track which products survive exponent alignment, and preserve sign and spatial occupancy even at zero magnitude.
The next section translates these requirements into measurable features and a three-layer power-wall solver.

%% file: tables/tab_platforms.tex
\begin{table}[t]
\centering
\caption{Platforms, fusion parameters ($L/F$), L2 and DRAM toggle slopes, power caps and measurement windows.}
\label{tab:platforms}
\begin{tblr}{
  colspec = {l l r r c c c c r},
  colsep = 3.0pt,
  rowsep = 0.8pt,
  row{1} = {font=\footnotesize\bfseries},
  rows = {font=\footnotesize},
}
\toprule
\acrshort{gpu} & Arch. & \acrshort{sm}s & \acrshort{tdp} (W) & FP16/BF16 ($L/F$) & FP8 ($L/F$) & L2/\acrshort{dram} $\beta_2$ (pJ/B) & Caps (W) & Win. \\
\midrule
  RTX 3090 Ti & Ampere & 84 & 450 & 8/24 & --- & 8.50/34.85 & 250--450 & 360 \\
  RTX 4090 & Ada Lovelace & 128 & 450 & 8/24 & 16/13 & 20.34/11.21 & 200--450 & 360 \\
  RTX 5090 & Blackwell & 170 & 575 & 16/25 & 32/25 & 3.16/15.64 & 400--575 & 288 \\
\bottomrule
\end{tblr}
\end{table}

%% file: sections/03-modeling-framework.tex
\section{Operand-Aware Power and Power-Wall Modeling}
\label{sec:modeling}

\subsection{Framework Overview}
\label{sec:modeling-overview}

\begin{figure}[t]
  \centering
  \includegraphics[width=\linewidth]{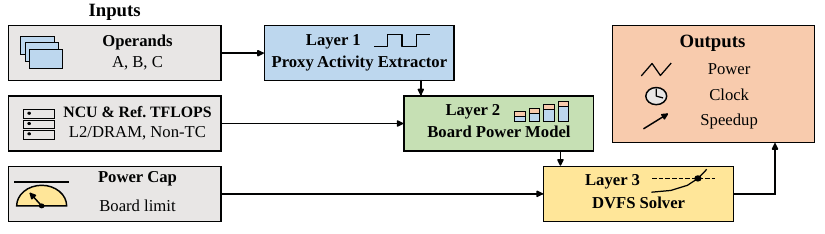}
  \caption{Three-layer \SysName{} framework: operands drive proxy \acrshort{fdpa} activity extraction, \acrshort{ncu} counters and reference throughput map activity to board power, and the power cap determines the feasible clock.}
  \Description{Architecture diagram of the three-layer Shunt framework with separate routed arrows feeding operands into Layer 1 Proxy Activity Extractor, NCU counters and reference-clock TFLOPS into Layer 2 Board Power Model, and power cap into Layer 3 DVFS Solver to output board power, clock, and speedup.}
  \label{fig:overview}
\end{figure}

\Cref{fig:overview} separates operand-aware power-wall prediction into three modular stages: extracting bit-level switching features from an operand sequence, converting that activity plus hardware counters into board power at a reference clock, and solving for the highest sustainable clock under a board power cap.
We calibrate each \acrshort{gpu} independently using only synthetic arithmetic, streaming, and frequency sweeps so held-out Transformer projections enter strictly at inference time.

\subsection{Layer 1: Probe-Aligned FDPA Activity Extraction}
\label{sec:modeling-layer1}

We emulate fused dot-product reduction in CUDA and Python following the unnormalized exponent-alignment semantics of MMA-Sim~\cite{Xie2026}.
This probe-aligned reference eliminates all \MetricLayerOneOrigMismatch{} numerical mismatches across \MetricLayerOneOutputs{} RTX~5090 probe outputs spanning six precision paths (FP16, BF16, FP8-E4M3, FP8-E5M2, TF32, and FP16-accumulation \texttt{halfout}, 11,008 outputs each, with 22,016 in FP16 and BF16), whereas on Ada both FP8-E4M3 and FP8-E5M2 lack an identified standard rounding mode and use \acrshort{rne} as a numerical approximation.
For full matrix projections, we sample three $16\times 8$ output tiles across the complete reduction dimension $K$ while preserving per-tile accumulator dependencies.

\paragraph{Multiplication and alignment.}
For a $w$-bit fraction, let $\bar d_A$ count expected nonzero radix-4 Booth digits including the hidden bit as an asymmetric-multiplier proxy, and let $b$ and $b_{\mathrm{hi}}$ sum marginal toggle probabilities across the full and upper halves of $B$'s fraction, respectively.
The interaction term $(\bar d_A-d_0)b$ captures deviations from dense inputs relative to $d_0=1+0.75\lfloor(w+1)/2\rfloor$.
Separate features sum exponent toggles across both inputs and approximate aligned reduction-tree transition density via the marginal toggle rate $2p(1-p)$ over aligned absolute-value bits.

\paragraph{Sign and feedback.}
Writing $T(p)=2p(1-p)$ for the independent-sample toggle probability, let $p_-$ denote the negative nonzero product fraction and $p_A,p_B$ the negative-zero fractions of $A$ and $B$.
We compute $a=T(p_-)$ and $\alpha_{\rm sign}=a+(1-2a)T(p_A+p_B-2p_Ap_B)$ on matrix projections, while register probes evaluate the empirical sign distribution directly.
Accumulator activity is modeled as $\mathbb I(\alpha_C>0)(1-\delta_{\rm drop})$, where $\alpha_C$ tracks output toggles and $\delta_{\rm drop}$ counts the fraction of nonzero products shifted out of the alignment window; on register probes we replace the indicator with $\mathbb I(C\ne0)\max(0,1-s_{\rm eff}/(F+1))$ for effective shift $s_{\rm eff}$.
These matrix estimators avoid per-element bit tracking across multi-thousand-dimension tensors, while register probes retain direct empirical distributions for synthetic calibration.

\paragraph{Spatial activity.}
We record live fractions for individual products, fusion groups, warps, and $A$ and $B$ elements, requiring all eight resident probe fragments or the full $16\times 8$ output tile at a $K$ step to be zero for warp idleness.
Stream toggle rates $\tau_A,\tau_B,\tau_D$ measure adjacent bit transitions in transferred data, traversing $B$ in logical $K\times N$ transposed order and evaluating $D$ on simulated FP32 outputs even on Blackwell kernels that write two-byte results.

\subsection{Layer 2: Hierarchical Board Power Decomposition}
\label{sec:modeling-layer2}

At calibration frequency $f_{\rm ref}$, the board power model sums idle power, arithmetic switching, memory-hierarchy transfers, and non-Tensor instruction issue costs:
\begin{equation}
P_{\rm ref}=P_{\rm idle}+P_{\rm tc}+P_{\rm smem}+P_{\rm L2}+P_{\rm DRAM}+10^{-12}\Ent r_{\rm nt}.
\label{eq:board-power}
\end{equation}
Each numerical format is fit by nonnegative least squares on register probes; given the Layer~1 feature vector $\mathbf x$ and Tensor Core utilization $u_{\rm tc}$,
\begin{equation}
P_{\rm tc}=\min(1,u_{\rm tc})(w_0+\mathbf w^\top\mathbf x),\qquad w_0,\mathbf w\ge0.
\label{eq:fdpa-power}
\end{equation}
This fit assigns nonnegative weights to the two mantissa sums, the Booth interaction, exponent and reduction-tree toggles, sign and accumulator feedback, and each of the five live fractions.
Holding all other features fixed, increasing a zero fraction can only preserve or reduce fitted power, though a real transformation such as injecting negative zeros can raise sign transitions even as magnitude occupancy declines.

The intercept $w_0$ absorbs the active \acrshort{sm} floor, while leave-one-class-out cross-validation selects linear $b$ for the $B$-mantissa feature on Ampere and $\sqrt{b/w}$ on Ada Lovelace and Blackwell; TF32 has a single dense calibration point and uses the intercept alone.

\paragraph{Traffic.}
Differential streaming microbenchmarks running from all-zero to random payloads isolate L2 and \acrshort{dram} transfer energies after subtracting idle and active floor power.
For memory tier $t$, per-launch stream bytes $s_{t,j}$, and launch rate $\lambda$, we fit per-byte energy in pJ including an activation step for waking an idle bus:
\begin{equation}
  P_{t}(\boldsymbol{\tau}, \mathbf{s}_t) = 10^{-12} \sum_{j \in \{A, B, D\}} \left[\beta_{t,0} + \beta_{t,1}\,\mathbb{I}(\tau_j > 0) + \beta_{t,2}\,\tau_j\right] s_{t,j}\,\lambda.
  \label{eq:bus-power}
\end{equation}
We partition measured total bytes across $A$, $B$, and $D$ by analytical traffic ratios so rounding $B$ alters transfer energy even at fixed nominal volume.
For shared memory, we scale the data-dependent increment with probe issue rate while keeping the active floor intact, expressing fitted coefficients as watts at calibration bandwidth $\mathrm{BW}_{\mathrm{smem,probe}}$ applied to modeled tile reads:
\begin{equation}
  P_{\mathrm{smem}}(\boldsymbol{\tau}, \mathbf{s}_{\mathrm{smem}}) = \sum_{j \in \{A, B\}} \left(\beta_{\mathrm{smem},0} + \beta_{\mathrm{smem},1}\,\tau_j\right) \frac{s_{\mathrm{smem},j}\,\lambda}{\mathrm{BW}_{\mathrm{smem,probe}}}.
  \label{eq:smem-power}
\end{equation}
Here $\tau_j$ is the mean bit-toggle rate of stream $j$, while L1 cache traffic is recorded for diagnostic comparison without an extra additive term.

\paragraph{Rates.}
\acrshort{ncu} provides L2 and \acrshort{dram} byte totals and warp instruction counts per kernel launch.
With original reference throughput $R$ in FLOP/s, peak register compute rate $R_{\max}$, and streaming memory bandwidth $B_{\max}$,
\begin{equation}
\lambda=\frac{R}{2MNK},\quad u_{\rm tc}=\frac{R}{R_{\max}},\quad
u_{\rm DRAM}=\frac{B_{\rm DRAM}\lambda}{B_{\max}},\quad
r_{\rm nt}=(I_{\rm total}-I_{\rm tc})\lambda .
\label{eq:ncu-rates}
\end{equation}
When transferring counter profiles across shapes, L2 bytes and instruction counts scale with total work while \acrshort{dram} bytes scale with compulsory traffic including output element width.
A single nonnegative regression on synthetic $4096^3$ residuals fits $\Ent$ in pJ per non-Tensor warp instruction.

\begin{figure}[t]
  \centering
  \includegraphics[width=\linewidth]{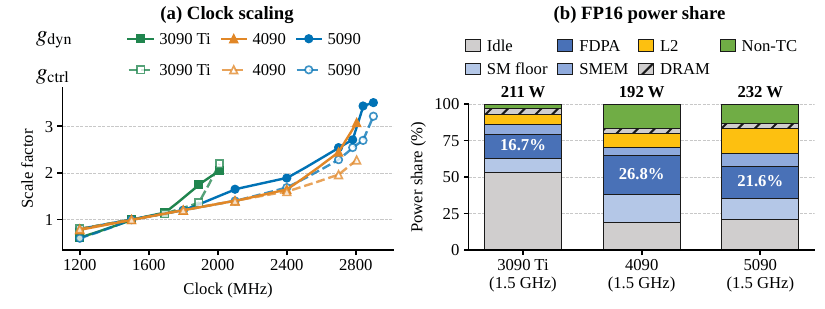}
  \caption{(a)~Isotonic dynamic and control frequency-scaling factors normalized to 1.5\,GHz. (b)~Predicted synthetic FP16 $4096^3$ board power breakdown at a locked 1.5\,GHz clock (211, 192, and 232\,W).}
  \Description{Two-panel calibration figure showing solid dynamic and dashed control isotonic frequency-scaling curves normalized to 1500 MHz across RTX 3090 Ti, RTX 4090, and RTX 5090 alongside descriptive normalized percentage stacked bars of 4096-cubed FP16 board power with total reference watts and calibration clocks labeled.}
  \label{fig:v2f-breakdown}
\end{figure}

\Cref{fig:v2f-breakdown}(b) compares the resulting component shares at a common 1.5\,GHz lock, where predicted synthetic FP16 totals reach 211, 192, and 232\,W across Ampere, Ada Lovelace, and Blackwell.
Because idle power alone exceeds half of Ampere's total at this clock, the same fractional reduction inside the arithmetic array translates into a smaller board-level power saving on RTX~3090~Ti than on RTX~4090.

\paragraph{Controls.}
We evaluate five modeling controls alongside \SysName{}: Tile-Traffic Proxy uses analytical traffic and \SysBytes{} substitutes measured L2 and \acrshort{dram} bytes (both omitting $\Ent$), whereas Counter-Only (constant per-format arithmetic cost and fixed bus toggles) and Static-Coeff.\ (adding operand Hamming weight) each fit their own $\Ent$.
Finally, \SysAnchor{} adds each projection's measured all-zero residual mapped to the calibration reference via $g_{\rm dyn}(1500)$.

\subsection{Layer 3: Isotonic DVFS Power-Wall Solver}
\label{sec:modeling-layer3}

Every power-cap prediction uses an independent 1.5\,GHz original-weight throughput reference so no target-cap runtime leaks into the solver; only Ada applies a $2805/1500$ ratio to align with its arithmetic calibration clock.

Because dynamic energy per cycle $P_{\rm dyn}(f)/f$ scales with $V(f)^2$ at fixed activity, we impose a nondecreasing isotonic regression on energy per cycle separately for dynamic and core-floor frequency sweeps.
Linearly interpolating the fitted energy per cycle $e(f)$ between calibration knots and holding it constant beyond the outer knots yields $g(f)=f\,e(f)/(f_{\rm ref}\,e(f_{\rm ref}))$ in \cref{fig:v2f-breakdown}(a), while idle power $P_{\rm idle}(f)$ is interpolated linearly.
Constraining power alone allowed measurement noise between 1,800 and 2,100\,MHz on Ada to form a non-physical power plateau that implied falling voltage; constraining energy per cycle eliminates that plateau (yielding dynamic factors of 1.2 and 1.4 relative to 1.5\,GHz, whose ratio matches the frequency ratio) while still requiring total power to rise monotonically with clock rate.

Let $P_{\rm dyn,ref}=P_{\rm ref}-P_{\rm idle}(f_{\rm ref})$, and define the core floor $H=\min(P_{\rm tc},\min(1,u_{\rm tc})P_{\rm core,ref})$ using synthetic zero-input references of 25.55, 85.50, and 37.77\,W across Ampere, Ada, and Blackwell.
With bandwidth throttling factor $\ell(f)=1/\max(1,u_{\rm DRAM}f/f_{\rm ref})$, total board demand at clock $f$ is
\begin{equation}
  P(f, X) = P_{\mathrm{idle}}(f) + g_{\mathrm{ctrl}}(f)\, H\, \ell(f) + g_{\mathrm{dyn}}(f)\, \bigl(P_{\mathrm{dyn,ref}}(X) - H\bigr)\, \ell(f).
  \label{eq:dvfs-power}
\end{equation}
Fifty steps of bisection solve for $f^*=\max\{f\in[0,f_{\max}]:P(f,X)\le P_{\rm cap}\}$, scaling throughput by $\rho=\min(f^*/f_{\rm ref},1/u_{\rm DRAM})$ and yielding a paired speedup of $100(\rho_1/\rho_0-1)\%$.
Under this formulation, two operand encodings can still converge to identical throughput whenever both hit the same boost or memory-bandwidth ceiling despite differing in power demand.

%% file: sections/04-codesign.tex
\section{Software Operand Shaping and Two-Tier Co-Design}
\label{sec:codesign}

\subsection{Pure Software Operand Shaping and Its Commercial Boundary}
\label{sec:codesign-sw}

The three-layer model in \cref{sec:modeling} shows that clearing low operand bits lowers both arithmetic switching and memory-bus energy, creating frequency headroom under a binding power cap.
Because model weights are reused across thousands of inference calls, rounding weights offline in software provides an immediate zero-kernel-overhead way to capture part of this headroom on unmodified commercial \acrshort{gpu}s.
Unlike low-bit quantization to FP8, mantissa rounding is format-preserving and kernel-invariant: workloads already deployed in FP16 or BF16 retain their exact tensor dimensions, memory layout, and dense \acrshort{gemm} kernels without retuning or dequantization overhead.
Moreover, the same operand-bit switching physics persists inside lower-precision formats, as the FP8-E4M3 signed-zero and sparsity sweeps in \cref{fig:microbench}(c,d) confirm.

Pure software rounding still hits a commercial boundary because internal pipeline registers and clock distribution remain outside software control.
Clearing trailing bits on an input wire does not stop transient transitions elsewhere in the datapath, and offline conversion locks each stored tensor to one static precision choice.
Keeping multiple copies of a weight matrix for different power caps inflates memory footprint, whereas rounding transient activations online in software adds instructions directly on the critical path.

\subsection{Choosing a Rounding Budget}
\label{sec:codesign-policy}

Truncation always moves finite nonzero numbers toward zero or leaves them unchanged, which can accumulate systematic magnitude bias across deep Transformer stacks.
By contrast, \acrshort{rne} increments the retained mantissa when the discarded fraction exceeds half a step and resolves exact ties to an even least-significant bit.
We therefore compare truncation and \acrshort{rne} at identical bit budgets using full token-distribution divergence alongside perplexity, exposing logit shifts that aggregate perplexity can mask.

In Qwen3.5-4B, interior feed-forward projections represent \SI{\MetricQwenFlopMlpPct}{\percent} of linear work, allowing a more aggressive budget there while protecting attention layers and boundary blocks (layers~0, 1, 30, and 31).
Our layer-mixed FP16 schedule clears six mantissa bits in interior feed-forward layers and four elsewhere, whereas BF16 uses four and three bits owing to its shorter 7-bit fraction.
Both deployment schedules target weight operand $B$, while dual-operand $A+B$ sweeps separately quantify sensitivity to activation perturbations.

\subsection{Two-Tier B-Column Hardware Co-Design}
\label{sec:codesign-arch}

\begin{figure}[t]
  \centering
  \includegraphics[width=\linewidth]{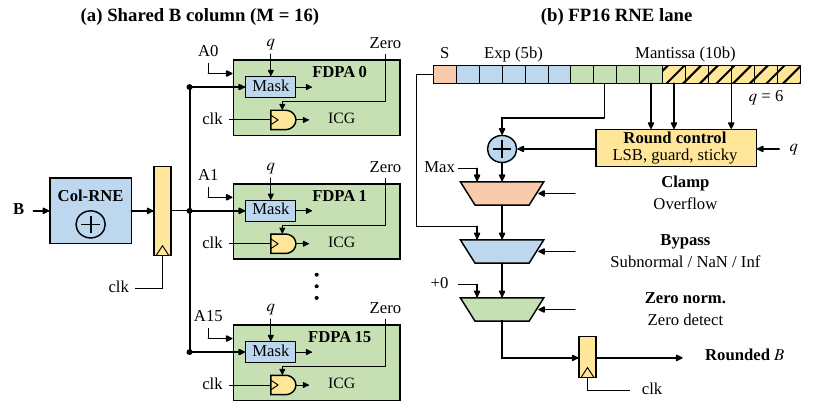}
  \caption{Two-tier B-column architecture: (a)~a registered column rounder serves $M=16$ \acrshort{fdpa} rows equipped with static mantissa masking and \acrshort{icg}, while (b)~each FP16 lane uses retained LSB, guard, and sticky bits to round before broadcast.}
  \Description{Two-panel hardware schematic showing the shared B-column pipeline register broadcasting to M equals 16 FDPA rows with an upstream column-shared FP16 RNE front-end and two separate per-channel control lines (precision control q driving the static B-operand mantissa mask and a zero-product detector driving ICG clock gates) paired with a single-lane FP16 RNE datapath detailing bit extraction, round control combining LSB, guard, and sticky bits, rounding adder, overflow clamp, bypass, zero normalization multiplexers, and output register.}
  \label{fig:codesign-arch}
\end{figure}

\Cref{fig:codesign-arch} decouples precision selection from per-cycle arithmetic switching.
Inside each \acrshort{fdpa} row, Static \gls{icg} combines two independent controls: a kernel-static 3-bit precision setting $q$ masks low significand bits of $B$ to suppress combinational switching, while zero-product detection and pipeline state drive \acrshort{icg} cells so pending products drain cleanly before gating the clock.
On raw unmodified inputs, clock power remains constant at 1.29\,mW across $q=0,4,6$.
Evaluating operands dynamically on every cycle would require per-lane comparators that amplify glitches, while replicating a full rounder inside every channel adds \SI[retain-explicit-plus]{\MetricPnrPerChRneArea}{\percent} area in our routed 45\,nm proxy.

\paragraph{Fixed weights.}
In our routed 45\,nm evaluation (\cref{sec:eval-pnr}), offline \acrshort{rne} pre-rounding on the unmodified baseline already captures most of the dense \acrshort{fdpa} power reduction (\SI{\MetricPnrRneSixPct}{\percent} at $q=6$ with zero area overhead) while also reducing memory-bus transitions.
Pairing offline \acrshort{rne} with Static \acrshort{icg} (\SI[retain-explicit-plus]{\MetricPnrStaticIcgArea}{\percent} area) is our preferred hardware configuration for static weights because it adds modest incremental savings on dense layers (\SI{\MetricPnrExtraIcgPct}{\percent} on Layer-0 and 0.92--1.42\,pp across non-zero-accumulator layers), delivers substantially larger zero-skipping gains on 2:4 sparse workloads (\SI{\MetricPnrSparseExtraIcgPct}{\percent}), and still achieves $\MetricPnrStaticIcgQwenSix$\% array power savings directly when fed raw unmodified weights.
In system projections, we apply the post-route pre-rounded active-power ratio once to the baseline arithmetic term and update L2 and \acrshort{dram} bus terms independently.

\paragraph{Changing operands or budgets.}
When precision must vary at run time across power caps or when operand $B$ is transient (such as an activation or key/value cache tile), Col-RNE plus Static \acrshort{icg} places a single registered 16-lane rounder upstream of the shared $B$-column broadcast register.
Amortized across $M=16$ consumer rows, the column front-end adds +0.83\% area (+0.99\% for Static \acrshort{icg}, totaling \SI[retain-explicit-plus]{\MetricPnrColRneMSixteenArea}{\percent} combined) while avoiding multiple stored weight copies, though receiving raw data forfeits upstream memory-bus savings and switching $q$ across consecutive tiles would require forwarding the precision tag alongside the data.

\paragraph{Lane semantics.}
Inside each FP16 rounder lane, both signed zeros normalize to $+0.0$, while subnormals, infinities, NaNs, and all nonzero values at $q=0$ bypass rounding unchanged.
For normal FP16 inputs with $1\le q\le 7$, the rounding adder increments the retained field whenever $\mathrm{guard}\land(\mathrm{sticky}\lor\mathrm{lsb})$ holds; a mantissa carry clears the fraction and increments the exponent, clamping at the largest finite exponent to the maximum fraction with $q$ trailing zeros rather than overflowing to infinity.
Preventing overflow into infinity preserves downstream accumulation stability, whereas signed-zero normalization alters only zero encoding, and exhaustive codeword verification checks every boundary case regardless of whether a weight corpus triggers saturation.

For both Offline \acrshort{rne} and Col-RNE paired with Static \acrshort{icg}, the upstream precision $q$ sets the pre-rounding bit count and the downstream \acrshort{fdpa} mask stays disabled ($q_{\rm down}=0$).
Because subnormals bypass the front-end and can retain nonzero low bits, we also run a full-network sensitivity check with downstream masking enabled (\cref{sec:eval-system}); all system estimates in \cref{tab:codesign-system} combine separately routed macro ratios across the matched projections per \acrshort{gpu}.

%% file: sections/05-methodology.tex
\section{Experimental Methodology}
\label{sec:methodology}

\subsection{Hardware Platforms and Telemetry Protocol}
\label{sec:meth-platforms}

We evaluate the three consumer \acrshort{gpu} platforms in \cref{tab:platforms} in chronological order throughout: RTX~3090~Ti (Ampere), RTX~4090 (Ada Lovelace), and RTX~5090 (Blackwell).
Register arithmetic models are fit to synthetic register probes collected at default clocks on RTX~3090~Ti (\MetricCalibArithAmpere{} samples, near 1,500\,MHz) and RTX~4090 (\MetricCalibArithAda{} samples, 2,792--2,805\,MHz) and at locked 1,492\,MHz on RTX~5090 (\MetricCalibArithBlackwell{} samples), paired with five-, seven-, and nine-point frequency sweeps, respectively; the Ada frequency sweep uses cooled idle power of 60.70\,W at 2,805\,MHz, while short Ampere frequency-sweep windows are corrected for active execution duty cycle.

Board power is obtained by dividing cumulative \gls{nvml} energy differences by elapsed window duration, and \acrshort{ncu} hardware counters are collected in separate runs to avoid instrumentation overhead.
Across our three platforms, the capture protocols reflect each card's archive provenance transparently:
\begin{itemize}
\item \textbf{RTX~5090 (Blackwell):} Arithmetic calibration, locked-clock evaluation (at 1,492\,MHz actual under a 1,500\,MHz target across 52 total locked cases: synthetic calibration plus 16 Qwen projections across original, \acrshort{rne}, and all-zero variants, yielding $n=16$ held-out original projections in \cref{tab:model-accuracy}), and power-cap sweeps executed on three physical RTX~5090 boards of the same SKU. Within the unified locked-clock capture, power and \acrshort{ncu} runs verify matched kernel launch symbols, $A$/$B$ tensor SHA-256 digests, and native two-byte FP16 or BF16 outputs; across the separate power-cap sweep, archives verify matched input SHA-256 digests, matrix shapes, launch counts, and two-byte output widths.
\item \textbf{RTX~4090 (Ada Lovelace):} The locked-clock capture covers 28 cases (synthetic calibration plus eight Qwen projections across three variants, giving $n=8$ held-out original projections in \cref{tab:model-accuracy}) using a single $256\times 128$-tile Tensor Core \acrshort{gemm} kernel family with four-byte FP32 outputs and matched launch symbols and input digests between power and \acrshort{ncu} runs, while the earlier power-cap sweep predates per-window symbol logging.
\item \textbf{RTX~3090~Ti (Ampere):} Held-out Qwen references were recorded at a locked 1,500\,MHz clock, whereas the legacy synthetic $4096^3$ control fit uses default-clock captures (1,449\,MHz actual, approximated at 1,500\,MHz) and shares original-weight \acrshort{ncu} counters between original and \acrshort{rne} variants, causing Counter-Only to predict zero change on Ampere by construction.
\end{itemize}

All 14 power-cap settings across the three cards use an independent 1.5\,GHz original-weight throughput reference and evaluate eight projections across original, \acrshort{rne}, and all-zero inputs over three rounds, yielding \MetricPowerCapWindowsTotal{} measurement windows (24 paired throughput ratios per cap).
Software rounding applies $q=6$ for FP16 and $q=3$ for BF16, while warm-up iterations and reversed execution order mitigate thermal drift (some 450\,W Ada windows still warm by 8--10$^\circ$C).

\subsection{Held-Out Workloads and Quality}
\label{sec:meth-workloads}

The held-out matrix suite combines dense projections from Qwen3.5-4B~\cite{Qwen2026Qwen35} with expert weights from Qwen4-35B-A3B~\cite{Qwen2026Qwen4} driven by BF16 forward-pass proxy activations.
On RTX~3090~Ti and RTX~4090, both FP16 and BF16 runs evaluate four projections per format ($n=8$): a query-branch slice $(2048,4096,2560)$, the first 4,608 rows of Layer-0 gate $(2048,4608,2560)$, Layer-16 down $(2048,2560,9216)$, and a first-eight expert gate/up matrix $(4096,8192,2048)$ fed by row-concatenated RMS-normalized query and gate inputs.
On RTX~5090, locked-clock evaluation spans ten dense and six expert cases ($n=16$), of which eight (four per format) match the power-cap sweep: five dense projections across four distinct dense layers, two concatenated routed-expert gate/up projections driven by Layer-31 input slices (with $\mathrm{SiLU}(\mathrm{gate})\odot\mathrm{up}$ for down), and one shared-expert down projection using the first 512 columns of the dense down input.
All cases exercise real trained weights under deterministic inputs without modeling dynamic token routing, and only synthetic $4096^3$ kernels calibrate $\Ent$.

Full-network language quality is measured on Qwen3.5-4B across \MetricQwenTokens{} WikiText-2 tokens~\cite{Merity2017} (\MetricQwenEvalTargets{} scored targets).
For each native precision, we record \gls{ppl} change ($\Delta$\acrshort{ppl}), mean \gls{kl} divergence against native logits, and Top-1/Top-5 token agreement, using batch size~8 for uniform $B$-only sweeps and batch size~4 for dual-operand $A+B$, layer-mixed, and \acrshort{rtl} runs (yielding the two native baselines documented in \cref{tab:qwen-accuracy}).
Exact FP16 \acrshort{rtl} evaluation maps all 65,536 inputs through a 128\,KiB lookup table matching the column front-end, with a second lookup table enabling the downstream mask.

\subsection{Physical Implementation and Projection}
\label{sec:meth-pnr}

Seven four-stage FP16-to-FP32 \acrshort{rtz} units ($L=16,F=25$) and the standalone 16-lane column front-end are synthesized with Yosys~0.68 and placed and routed with OpenROAD~26Q4~\cite{Ajayi2019,Kahng2021} in Nangate 45\,nm at the typical corner (250\,MHz target, 50\% utilization, 0.2\,ns single-channel and 0.5\,ns front-end input/output delay constraints).
OpenRCX extracts post-route parasitics and OpenROAD~26Q2 performs VCD power readback across identical zero-delay and timed simulations; timed traces model conditional cell paths and per-receiver inertial interconnect delays at 1\,ps resolution without Icarus timing-check blocks, while timing closure is verified independently by static timing analysis and \gls{cts} buffer counts are taken from the final routed netlists.

The primary stimulus replays 509 valid vectors from Qwen3.5-4B Layer-0 gate projection ($C=0$, where BF16-origin normal weights carry three trailing FP16 zero bits alongside 49 subnormal $B$ entries), complemented by \MetricPnrNzLayers{} cross-layer traces (Layer-0 gate, Layer-15 query, Layer-16 down, and Layer-31 down, 509 vectors each) with \MetricPnrNzFraction{}\% non-zero accumulated partial sums $C$ and a synthetic 2:4 sparse Gaussian stress trace.
Combined table projections use the primary 0.2\,ns column front-end replay (1.9035\,mW at $q=6$); additional sensitivity checks replaying the front-end at its \MetricPnrFrontPhase{}\,ns timing constraint (\MetricPnrFrontSixMw{}\,mW, $4.45\times 10^{-7}$ ratio shift) and evaluating steady-state windows starting at \MetricPnrSteadyStart{}\,ns simulation time (excluding the initial 20.8\,ns of recorded activity starting at 14.2\,ns, as the testbench has no reset port) across \MetricPnrSteadyLayers{} layers (Layer-0 and Layer-16) shift all relative power deltas by less than \MetricPnrSteadyBound{}\,pp.

We define delay-induced glitch share as $(P_{\rm timed}-P_{\rm zero})/P_{\rm timed}$ using identical vectors on the same routed netlist, subtracting leakage from the denominator for the active-power share.
For the column-shared combination, the per-channel active numerator adds $1/M$ of the front-end active power to the pre-rounded channel active power before normalizing against the baseline.
Given an active-power ratio $r$, system projections bound hardware impact between FDPA-only ($P'_{\rm tc}=H+r(P_{\rm tc}-H)$) and Full-TC ($P'_{\rm tc}=rP_{\rm tc}$), re-clipping $H$ against $P'_{\rm tc}$ and adding area-scaled leakage $(\Delta\mathrm{Area}/100)\Fstatic P_{\rm idle}$ with $\Fstatic=0.10$ by default.
Within each projection, mixed-precision schedules aggregate throughput ratios by FLOP-weighted harmonic mean and energy savings by arithmetic mean before taking medians across projections.

%% file: sections/06-evaluation.tex
\section{Evaluation}
\label{sec:evaluation}

\subsection{Locked-Clock Power Accuracy}
\label{sec:eval-model}

\input{tables/tab_model_accuracy}

\begin{figure}[t]
  \centering
  \includegraphics[width=\linewidth]{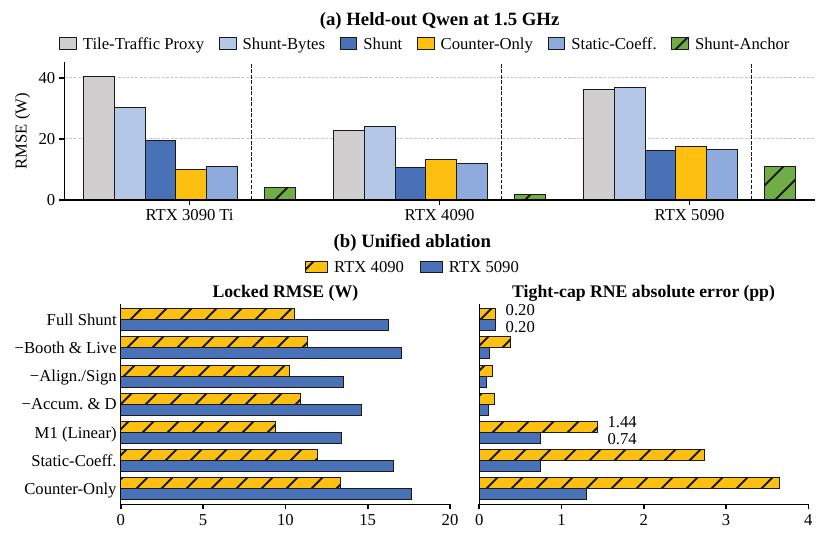}
  \caption{(a)~Held-out power \acrshort{rmse} at 1.5\,GHz comparing five blind models against the anchored reference (rightmost bar). (b)~Same-protocol feature ablation on RTX~4090 and RTX~5090 comparing locked-clock \acrshort{rmse} (left) against tight-cap \acrshort{rne} speedup error (right), where $-$Booth \& Live jointly drops Booth and spatial-occupancy features and $-$Accum.\ \& D jointly drops accumulator feedback and output $D$-stream toggles.}
  \Description{Two-panel evaluation figure plotting out-of-distribution power RMSE across five blind model configurations plus Shunt-Anchor on the right at locked 1.5 GHz clocks alongside a unified same-protocol ablation on RTX 4090 and RTX 5090 comparing locked RMSE against tight-cap RNE speedup absolute error across Full Shunt, minus Booth and Live, minus Alignment/Sign, minus Accumulator and D, M1 Linear, Static-Coeff., and Counter-Only.}
  \label{fig:rq1-model}
\end{figure}

\Cref{tab:model-accuracy,fig:rq1-model}(a) evaluate held-out Qwen board power at a locked 1.5\,GHz clock.
On RTX~4090, blind \SysName{} reaches \MetricShuntRmseAda{}\,W \acrshort{rmse}, \MetricShuntMapeAda{}\% \gls{mape}, and \MetricShuntBiasAda{}\,W bias, outperforming every blind baseline including Static-Coeff.\ (11.93\,W), Counter-Only (\MetricCounterRmseAda{}\,W), and Tile-Traffic Proxy (\MetricOldRmseAda{}\,W), while zero-input anchoring cuts \acrshort{rmse} further to \MetricAnchorRmseAda{}\,W.
On RTX~5090, matched kernel, tensor, and native two-byte output captures yield \MetricShuntRmseBlackwell{}\,W \acrshort{rmse} and \MetricShuntMapeBlackwell{}\% \acrshort{mape}, with a small \MetricShuntBiasBlackwell{}\,W aggregate bias reflecting partial cancellation between FP16 (\MetricShuntBiasBlackwellFp{}\,W) and BF16 ($\MetricShuntBiasBlackwellBf$\,W).

On RTX~3090~Ti, Counter-Only reports a lower absolute \acrshort{rmse} than \SysName{} (\MetricCounterRmseAmpere{} versus \MetricShuntRmseAmpere{}\,W) because its fitted control cost inflates from \MetricEntAmpere{} to \MetricCounterEntAmpere{}\,pJ per instruction, absorbing a negative board offset at the cost of zero operand sensitivity at fixed counts.

The unified same-protocol ablation in \cref{fig:rq1-model}(b) reinforces this offset--sensitivity separation on RTX~4090 and RTX~5090.
Jointly removing Booth recoding deltas and spatial-occupancy (live) features ($-$Booth \& Live) degrades locked \acrshort{rmse} on both boards, whereas the linear unpaired model (M1) achieves slightly lower locked \acrshort{rmse} (\MetricMOneRmseAda{}\,W on Ada and \MetricMOneRmseBlackwell{}\,W on Blackwell) yet inflates tight-cap \acrshort{rne} speedup error to \MetricMOneTightErrorAda{}\,pp and \MetricMOneTightErrorBlackwell{}\,pp, which is \MetricMOneErrorRatioAda{}$\times$ and \MetricMOneErrorRatioBlackwell{}$\times$ worse than full \SysName{}'s \MetricFullTightErrorAda{} and \MetricFullTightErrorBlackwell{}\,pp.
Jointly removing accumulator feedback and output $D$-stream toggles ($-$Accum.\ \& D) increases locked \acrshort{rmse} on RTX~4090 (10.53 to 10.94\,W) while reducing it on RTX~5090 (16.23 to 14.62\,W); removing alignment and sign features slightly trims locked \acrshort{rmse} on dense Qwen matrices where exponents cluster tightly, though those terms remain necessary under wide exponent spans, signed zeros, and sparse regimes (\cref{fig:microbench}).

\subsection{Measured Throughput under Power Caps}
\label{sec:eval-sw}

\input{tables/tab_software_powercap}

\begin{figure}[t]
  \centering
  \includegraphics[width=\linewidth]{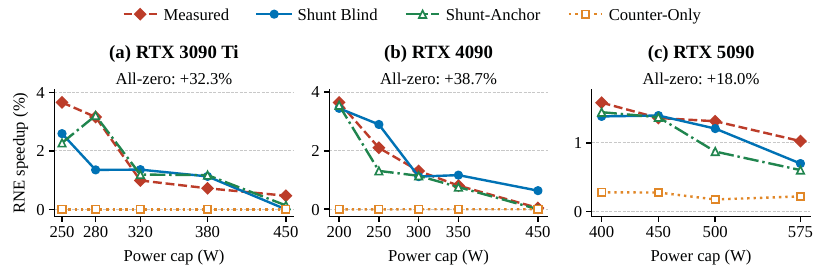}
  \caption{Paired median software \acrshort{rne} speedups across the power-cap sweep, with tightest-cap all-zero gains annotated above each panel; note the smaller vertical scale in~(c).}
  \Description{Three-panel power-cap sweep figure plotting measured paired-median RNE speedup curves against Shunt, Shunt-Anchor, and Counter-Only curves across power caps, with tightest-cap all-zero speedup annotations on RTX 3090 Ti, RTX 4090, and RTX 5090, where panel c uses a smaller vertical axis scale.}
  \label{fig:rq2-powercap}
\end{figure}

At the tightest caps of 250, 200, and 400\,W, offline \acrshort{rne} yields paired median speedups of \MetricSwRneTightAmpere{}\%, \MetricSwRneTightAda{}\%, and \MetricSwRneTightBlackwell{}\% across 21/24, 24/24, and 24/24 positive pairs (\cref{tab:software-powercap,fig:rq2-powercap}).
All-zero inputs establish an upper power-wall headroom of \SIrange{\MetricSwZeroTightLow}{\MetricSwZeroTightHigh}{\percent} by destroying the computation, whereas at default \acrshort{tdp} limits the software gains narrow (\MetricSwRneDefAda{}\% at 450\,W on Ada lies within run-to-run thermal noise).

\paragraph{Solver accuracy and per-projection spread.}
Using independent 1.5\,GHz references and monotonic energy-per-cycle curves eliminates the 1,800--2,100\,MHz plateau on Ada, so blind \SysName{} predicts \MetricBlindRneTightAda{}\% and \SysAnchor{} predicts \MetricAnchorRneTightAda{}\% against \MetricSwRneTightAda{}\% measured at 200\,W.
On Blackwell at 400\,W, the blind median is \MetricBlackwellAllRne{}\% across all 16 projections and \MetricBlackwellPairedRne{}\% across the eight paired projections, keeping absolute blind errors in paired medians within \MetricSwRneMaxTightErr{}\,pp at the tightest caps and \MetricSwRneMaxAllErr{}\,pp across all 14 settings.

Evaluating individual projections rather than medians yields per-projection \acrshort{rmse} and mean absolute error of \MetricProjRmseAmpere{}/\MetricProjMaeAmpere{}\,pp on Ampere (\MetricProjHitsAmpere{} directional hits across all caps), \MetricProjRmseAda{}/\MetricProjMaeAda{}\,pp on Ada (\MetricProjHitsAda{} hits), and \MetricProjRmseBlackwell{}/\MetricProjMaeBlackwell{}\,pp on Blackwell (\MetricProjHitsBlackwell{} hits); at the tightest cap on each card, per-projection \acrshort{rmse}, mean absolute error, and directional agreement are \MetricProjTightRmseAmpere{}/\MetricProjTightMaeAmpere{}\,pp (\MetricProjTightHitsAmpere{}), \MetricProjTightRmseAda{}/\MetricProjTightMaeAda{}\,pp (\MetricProjTightHitsAda{}), and \MetricProjTightRmseBlackwell{}/\MetricProjTightMaeBlackwell{}\,pp (\MetricProjTightHitsBlackwell{}).
The single tight-cap directional miss occurs on an Ampere FP16 expert projection whose measured three-round median is $\MetricAmpereNegativeMeasured$\% while \SysName{} predicts \MetricAmpereNegativeShunt{}\%.
At 250\,W on Ampere, raw Tensor Core utilization reaches \MetricAmpereRawUtil{} (clipped to 1.0 in \cref{eq:fdpa-power}) alongside \MetricAmpereFreqRmse{}\,MHz blind frequency \acrshort{rmse} and \MetricAmpereThroughputMape{}\% throughput \acrshort{mape}, even while the paired \acrshort{rne} delta error stays within $\MetricShuntRneErrAmpere$\,pp.

\paragraph{Independent counter test and memory-traffic attribution.}
Supplying Counter-Only with independently measured original and \acrshort{rne} counters on all eight Ada and 16 Blackwell projections confirms that L1 cache traffic and non-Tensor warp instructions remain identical (0.00\% change on both cards).
L2 traffic varies by at most 0.021\% on Ada and 2.65\% across all 16 Blackwell projections (1.00\% across the eight paired cases), whereas individual \acrshort{dram} byte counts vary by up to 42.33\% on Ada and 72.32\% across all 16 Blackwell cases (54.38\% relative change on the paired Layer-15 output projection in FP16), potentially reflecting small \acrshort{dram} traffic denominators in largely L2-resident \acrshort{gemm}s, cache eviction timing, or hardware framebuffer compression on zeroed trailing bits.

Even with these per-variant memory counters, Counter-Only predicts near 0.00\% speedup on Ada and 0.17--0.28\% across caps on Blackwell: on the eight matched projections at 400\,W, its 0.28\% median misses 82.4\% of the \MetricSwRneTightBlackwell{}\% measured gain, and on the case with the largest absolute \acrshort{dram} byte reduction (Layer-31 dense down projection in FP16, 64.3\,MB reduction) Counter-Only predicts \MetricDenseDownCounter{}\% against \MetricDenseDownMeasured{}\% measured (\SysName{} predicts \MetricDenseDownShunt{}\%).
As a model sensitivity analysis, freezing every \acrshort{ncu} counter at its original-weight value while updating only operand switching features leaves Ada's blind 200\,W prediction unchanged at \MetricRneFixedAda{}\% (matching \MetricRneIndependentAda{}\% with independent counters) and retains \MetricRneFixedBlackwell{}\% on Blackwell at 400\,W (roughly 72\% of the \MetricSwRneTightBlackwell{}\% measured paired median, versus \MetricRneIndependentBlackwell{}\% with independent counters), showing that the model attributes most of its predicted speedup to operand bit activity rather than \acrshort{dram} byte shifts.

\paragraph{Energy and extreme inputs.}
At a locked 1.5\,GHz clock, software \acrshort{rne} lowers measured energy per FLOP by 2.44\%, 5.11\%, and 3.18\% across Ampere, Ada, and Blackwell, whereas under a binding cap the board trades saved power for frequency at a rate governed by each card's $V(f)^2 f$ slope and boost ceiling.
All-zero inputs expose larger blind extrapolation errors (\MetricShuntZeroErrAda{}\,pp at 200\,W on Ada), whereas \SysAnchor{} reduces that error to \MetricAnchorZeroErrAda{}\,pp by anchoring the reference-clock zero-input offset and isolating frequency extrapolation.

\subsection{Post-Route Power and Clock Distribution}
\label{sec:eval-pnr}

\input{tables/tab_pnr_45nm}

\begin{figure}[t]
  \centering
  \includegraphics[width=\linewidth]{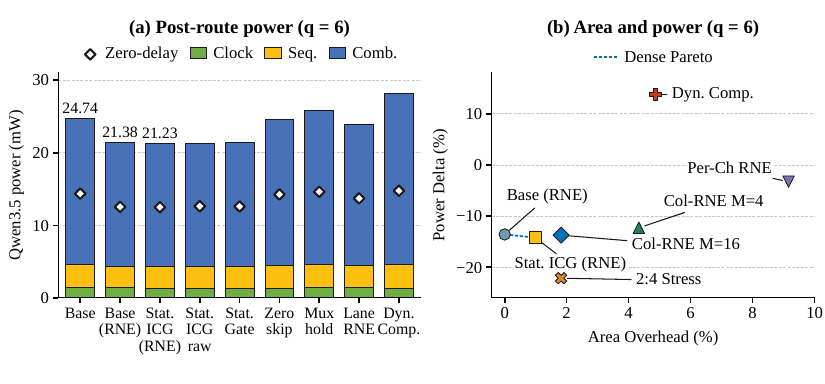}
  \caption{(a)~Post-route 45\,nm power breakdown at $q=6$ on Qwen3.5 Layer-0 with zero-delay total-power markers evaluated at $q=6$. (b)~Area overhead versus total power delta across dense configurations (linked along the dense Pareto front) and the 2:4 sparse Gaussian stress test.}
  \Description{Two-panel post-route 45 nm evaluation figure showing stacked clock, sequential, and combinational power with zero-delay diamonds across nine Qwen3.5 configurations including Base RNE and Static ICG RNE, alongside an area overhead versus power delta scatter plot with a dashed dense Pareto front and a separate 2:4 sparse Gaussian stress test point.}
  \label{fig:rq3-pnr}
\end{figure}

All seven four-stage units and the standalone column front-end close timing at 250\,MHz with zero design-rule violations (\cref{tab:pnr-45nm,fig:rq3-pnr}).
On the Qwen3.5 Layer-0 trace, baseline $L=16,F=25$ power climbs from 14.36\,mW at zero delay to \MetricPnrRawMw{}\,mW under conditional cell and interconnect delays, placing delay-induced glitch power at \MetricPnrQwenGlitchTot{}\% of total power and \MetricPnrQwenGlitchAct{}\% of active power after subtracting \MetricPnrQwenLeakageMw{}\,mW of leakage.

\paragraph{Dynamic comparison and accuracy-versus-power mismatch.}
Dynamic Comparator Gating adds \MetricPnrDynGateArea{}\% area, lowers maximum frequency from 263.6 to 254.0\,MHz, and raises total power by \MetricPnrAfZeroCost{}\% even in exact lossless mode ($q=0$, \MetricPnrAfZeroChanged{} outputs changed, relative $L_2=\MetricPnrAfZeroLtwo{}$).
At $q=6$, its power increases further to 28.16\,mW (\MetricPnrDynGateQwenSix{}\%), with combinational power jumping from 20.13 to 23.48\,mW as comparator logic and dynamic enables amplify transient switching (aggregate power and timing cannot localize individual late transitions).
Importantly, the dynamic and static mechanisms operate at different output fidelities at the same control code: at $q=6$, dynamic comparison alters only \MetricPnrAfSixChanged{} outputs (relative $L_2$ of \MetricPnrAfSixLtwo{}), whereas static mantissa gating and pre-rounded \acrshort{rne} alter all \MetricPnrStaticSixChanged{} outputs with vector relative $L_2$ errors of \MetricPnrStaticSixLtwo{} and \MetricPnrRneSixLtwo{}, respectively.
Because Layer-0 weights originate from BF16, all normal FP16 entries already carry three trailing zero mantissa bits (only 31 subnormal entries have nonzero low bits), so $q\le 3$ leaves both static truncation and \acrshort{rne} outputs unchanged on this trace.

\paragraph{Net hardware attribution and clock-tree separation.}
Evaluating the unmodified baseline netlist on pre-rounded \acrshort{rne} inputs cleanly isolates software shaping from circuit gating: pure pre-rounding already lowers baseline power from \MetricPnrRawMw{} to \MetricPnrFedMw{}\,mW at $q=6$ ($-\MetricPnrRneSixPct{}\%$, saving \MetricPnrRneSixMw{}\,mW with zero area overhead, and \MetricPnrRneFourMw{}\,mW or $-\MetricPnrRneFourPct{}\%$ at $q=4$).
Adding Static \acrshort{icg} (\MetricPnrStaticIcgArea{}\% area) reduces pre-rounded Layer-0 power further to \MetricPnrFedIcgMw{}\,mW, contributing an incremental \MetricPnrExtraIcgMw{}\,mW (\MetricPnrExtraIcgPct{}\%) on dense Layer-0 and \MetricPnrSparseExtraIcgMw{}\,mW (\MetricPnrSparseExtraIcgPct{}\%) on the 2:4 sparse Gaussian stress test via zero-product clock gating; when fed raw unmodified inputs, Static \acrshort{icg} directly lowers total power to 21.33\,mW ($\MetricPnrStaticIcgQwenSix$\%).
During physical implementation, \acrshort{cts} replicates the 16 clock-gating cells into 111 gated drivers and cuts ordinary clock buffers from 228 to 64.
Comparing Static Mantissa Gate against Static Mantissa \acrshort{icg} isolates clock-gating effects cleanly: across $q$, total power differs by only 0.11--\MetricPnrGateIcgTotalDelta{}\,mW, comprising \MetricPnrGateIcgClockDelta{}\,mW in clock power (1.335 to 1.287\,mW), $\MetricPnrGateIcgSeqDelta$\,mW in sequential power, and \MetricPnrGateIcgCombDelta{}\,mW in combinational power at $q=6$, showing that combinational reductions rather than clock-tree savings dominate dense power drops.

\paragraph{Cross-layer non-zero-accumulator generalization.}
Across \MetricPnrNzLayers{} Qwen3.5 layers with \MetricPnrNzFraction{}\% non-zero accumulated partial sums $C$ (Layer-0 gate, Layer-15 query, and Layer-16 and Layer-31 down projections), baseline delay-induced glitch share remains high at \SIrange{\MetricPnrNzGlitchLow}{\MetricPnrNzGlitchHigh}{\percent}.
Pre-rounding at $q=6$ cuts baseline power by $\MetricPnrNzRneLow$ to $\MetricPnrNzRneHigh$\%, pairing with Static \acrshort{icg} reaches $\MetricPnrNzOfflineLow$ to $\MetricPnrNzOfflineHigh$\% (adding \MetricPnrNzExtraIcgPpLow{} to \MetricPnrNzExtraIcgPpHigh{}\,pp beyond pure pre-rounding), raw Static \acrshort{icg} saves $\MetricPnrNzRawIcgLow$ to $\MetricPnrNzRawIcgHigh$\%, and dynamic comparison still increases power by \MetricPnrNzAfZeroLow{} to \MetricPnrNzAfZeroHigh{}\% at $q=0$ and \MetricPnrNzAfSixLow{} to \MetricPnrNzAfSixHigh{}\% at $q=6$; evaluating steady-state windows starting at \MetricPnrSteadyStart{}\,ns simulation time across \MetricPnrSteadyLayers{} layers (Layer-0 and Layer-16) shifts all deltas by less than \MetricPnrSteadyBound{}\,pp.

\paragraph{Column sharing and sparse stress.}
For runtime precision control, the standalone column front-end reaches \MetricPnrColRneFmax{}\,MHz, matches all \MetricPnrColRneExhaustive{} FP16 input--precision combinations across \acrshort{rtl} and post-route netlists, and draws 1.9035\,mW at $q=6$ under the primary 0.2\,ns replay used in \cref{tab:pnr-45nm,tab:codesign-system} (replaying its \MetricPnrFrontPhase{}\,ns timing constraint yields \MetricPnrFrontSixMw{}\,mW, a $4.45\times 10^{-7}$ active-ratio shift leaving all table values unchanged).
Amortizing $1/16$ of this front-end power onto the pre-rounded channel yields 21.35\,mW ($\MetricPnrColRneMSixteenQwenSix$\% at $M=16$, versus $\MetricPnrColRneMFourQwenSix$\% at $M=4$), reaching $\MetricPnrStaticIcgSparseSix$\% (Static \acrshort{icg}) and $\MetricPnrColRneMSixteenSparseSix$\% ($M=16$ combined) on the 2:4 sparse Gaussian circuit stress test without evaluating pruning accuracy.
As noted in \cref{tab:pnr-45nm}, these combined estimates exclude integrated array broadcast wiring delay and capacitance.

\subsection{Language Quality and Conditional Speedup Projections}
\label{sec:eval-system}

\input{tables/tab_qwen_accuracy}

\begin{figure}[t]
  \centering
  \includegraphics[width=\linewidth]{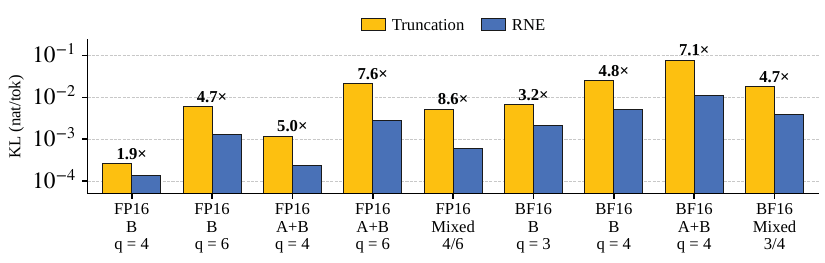}
  \caption{\acrshort{kl} divergence from native Qwen3.5-4B logits on WikiText-2, comparing truncation against \acrshort{rne} at matched bit budgets across uniform $B$, dual-operand $A+B$, and layer-mixed schedules.}
  \Description{Grouped logarithmic bar chart comparing Qwen3.5-4B unscaled KL divergence relative to native FP16 and BF16 logits across nine truncation versus RNE policy pairs spanning uniform B-only, dual-operand A plus B, and layer-mixed 4/6 and 3/4 schedules with powers-of-ten vertical ticks.}
  \label{fig:rq4-qwen}
\end{figure}

\paragraph{Quality.}
Across all nine matched precision pairs in \cref{tab:qwen-accuracy,fig:rq4-qwen}, \acrshort{rne} reduces \acrshort{kl} divergence by 1.9--8.6$\times$ relative to truncation.
For dual-operand BF16 $A+B$ at $q=4$, \acrshort{rne} cuts the \acrshort{ppl} penalty from \MetricQwenBfAbCutFourDeltaPpl{} to \MetricQwenBfAbRneFourDeltaPpl{}, while on Layer-Mixed (4/6) FP16 truncation slightly lowers sample \acrshort{ppl} despite inflating logit divergence by \MetricQwenFpMixKlRatio{}$\times$ relative to \acrshort{rne} (which preserves the native Top-1 token on \MetricQwenFpMixRneTopOne{}\% of targets).
Across all \MetricRtlElements{} FP16 weights, \MetricRtlSubnormal{} are subnormal, \MetricRtlNegativeZero{} encode negative zero, and zero values trigger finite saturation at $q=4$ or $q=6$.
Evaluating the exact FP16 front-end lookup table yields Layer-Mixed (4/6) $\Delta\mathrm{PPL}=+0.0116$ (\MetricRtlFrontMixedDeltaPpl{} unrounded), and leaving the downstream mask active changes this by only $1.3\times 10^{-4}$ to $+0.0118$ (\MetricRtlCombinedMixedDeltaPpl{}) even though masking affects subnormal encodings.

\input{tables/tab_codesign_system}

\begin{figure}[tbp]
  \centering
  \includegraphics[width=\linewidth]{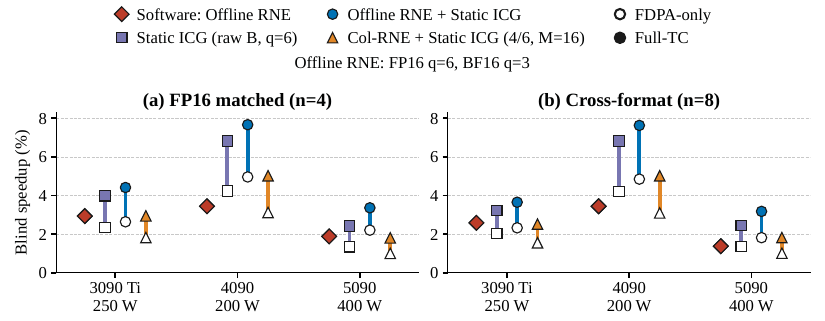}
  \caption{Blind tight-cap speedup projections comparing software offline \acrshort{rne} against modeled hardware bounds (FDPA-only to Full-TC) for (a)~the matched FP16 subset ($n=4$ per \acrshort{gpu}) and (b)~the eight-projection cross-format scenario ($n=8$).}
  \Description{Two-panel dumbbell chart of blind Shunt projected tight-cap speedups on RTX 3090 Ti at 250 W, RTX 4090 at 200 W, and RTX 5090 at 400 W for (a) FP16 matched n=4 and (b) Cross-format n=8 comparing software offline RNE diamonds against FDPA-only to Full-TC intervals for static ICG, offline RNE with static ICG, and column-shared online RNE.}
  \label{fig:rq4-system}
\end{figure}

\paragraph{Conditional speedup projections.}
\Cref{tab:codesign-system,fig:rq4-system} separate conditional tight-cap projections into two scopes: the matched FP16 subset ($n=4$ per \acrshort{gpu}), where circuit $q=6$ and bus $q=6$ align in format and bit budget (while retaining the software bus approximation and subnormal boundary), and the eight-projection cross-format transfer scenario ($n=8$), which applies FP16 circuit active-power ratios to BF16 projections alongside bus $q=6/3$.
Each interval spans the FDPA-only and Full-TC scaling bounds for modeled hardware changes under a tight cap (only the software \acrshort{rne} baseline runs on commercial silicon), with upstream pre-rounding at $q$ and the downstream mask disabled ($q_{\rm down}=0$).

On the matched FP16 subset, Offline \acrshort{rne} plus Static \acrshort{icg} achieves the largest projected blind gains among the compared hardware schemes on every card (and the highest Full-TC upper bounds): \MetricFpMatchedAmpere{}\% on RTX~3090~Ti (where the FDPA-only lower bound lies below the 2.94\% software prediction), \MetricFpMatchedAda{}\% on RTX~4090, and \MetricFpMatchedBlackwell{}\% on RTX~5090.
In the eight-projection cross-format scenario, blind intervals are \MetricCodesignOfflineIcgAmpereFdpa{}--\MetricCodesignOfflineIcgAmpereFull{}\%, \MetricCodesignOfflineIcgAdaFdpa{}--\MetricCodesignOfflineIcgAdaFull{}\%, and \MetricCodesignOfflineIcgBlackwellFdpa{}--\MetricCodesignOfflineIcgBlackwellFull{}\%, closely matching the anchored predictions at each corresponding scaling endpoint on Ada (\MetricCodesignOfflineIcgAnchorAdaFdpa{}--\MetricCodesignOfflineIcgAnchorAdaFull{}\%) and Blackwell (\MetricCodesignOfflineIcgAnchorBlackwellFdpa{}--\MetricCodesignOfflineIcgAnchorBlackwellFull{}\%) while Ampere remains more offset-sensitive (\MetricCodesignOfflineIcgAnchorAmpereFdpa{}--\MetricCodesignOfflineIcgAnchorAmpereFull{}\%, where measured software gain and the blind Full-TC upper bound both round to \MetricSwRneTightAmpere{}\%, precluding an incremental hardware claim there).
As a cross-format bus sensitivity check, restoring BF16 bus activity to unmodified original values shifts the eight-projection blind intervals to \MetricNoBfBusAmpere{}\%, \MetricNoBfBusAda{}\%, and \MetricNoBfBusBlackwell{}\%.

Ada exhibits the highest projected speedup across both scopes because it carries the largest modeled dynamic \acrshort{fdpa} share (\cref{fig:v2f-breakdown}(b)).
For static weights, offline rounding reduces both array and memory-bus switching, whereas the 16-way column rounder trades away upstream bus savings and adds area in exchange for runtime precision control or transient-operand support; layer-mixed schedules trade modest throughput for higher token fidelity than uniform six-bit rounding.
At a locked 1.5\,GHz clock, the same blind calculation projects \SIrange{\MetricCodesignOfflineIcgEnergyFdpaLow}{\MetricCodesignOfflineIcgEnergyFullHigh}{\percent} energy savings for the cross-format offline combination, and varying the leakage fraction $\Fstatic$ from 0.05 to 0.20 shifts the Ada mixed column interval only from \MetricAdaLeakLowFdpa{}--\MetricAdaLeakLowFull{}\% to \MetricAdaLeakHighFdpa{}--\MetricAdaLeakHighFull{}\%, far smaller than the span between FDPA-only and Full-TC scaling.

%% file: tables/tab_model_accuracy.tex
\begin{table}[t]
\centering
\caption{Held-out Qwen power at 1.5 GHz, reporting \acrshort{rmse} (W) / \acrshort{mape} (\%) / bias (W); only synthetic $4096^3$ inputs calibrate $\Ent$, while \SysAnchor{} adds an all-zero reference.}
\label{tab:model-accuracy}
\begin{tblr}{
  colspec = {l r r r },
  colsep = 3pt,
  rowsep = 0.9pt,
  row{1} = {font=\footnotesize\bfseries},
  rows = {font=\footnotesize},
}
\toprule
Model & 3090~Ti ($n=8$) & 4090 ($n=8$) & 5090 ($n=16$) \\
\midrule
Tile-Traffic Proxy & 40.58 / 14.93 / $-$39.81 & 22.70 / 12.85 / $-$20.64 & 36.22 / 12.58 / $-$27.15 \\
\SysBytes{} & 30.30 / 11.29 / $-$30.01 & 24.15 / 14.57 / $-$23.22 & 36.73 / 12.22 / $-$26.40 \\
\SysName{} & 19.36 / 7.12 / $-$18.91 & 10.53 / 5.63 / +5.73 & 16.23 / 7.03 / +1.35 \\
Counter-Only & 10.04 / 2.92 / $-$7.58 & 13.37 / 7.42 / +8.56 & 17.66 / 7.87 / +7.46 \\
Static-Coeff. & 10.92 / 3.55 / $-$9.34 & 11.93 / 6.42 / +7.29 & 16.54 / 7.31 / +6.41 \\
\midrule
\SysAnchor{} & 4.25 / 1.34 / $-$3.24 & 1.76 / 0.99 / $-$0.83 & 10.98 / 4.27 / $-$8.89 \\
\bottomrule
\end{tblr}
\end{table}

%% file: tables/tab_software_powercap.tex
\begin{table}[t]
\centering
\caption{Measured paired speedups and prediction errors across \MetricPowerCapWindowsTotal{} windows, using an independent 1.5 GHz original-weight throughput reference at every cap.}
\label{tab:software-powercap}
\begin{tblr}{
  colspec = {l r r r r r r r r},
  colsep = 3.2pt,
  rowsep = 0.85pt,
  row{1-2} = {font=\footnotesize\bfseries},
  rows = {font=\footnotesize},
}
\toprule
\SetCell[r=2]{l} \acrshort{gpu} & \SetCell[r=2]{r} Cap (W) & \SetCell[r=2]{r} Win. & \SetCell[c=3]{c} Orig $\to$ \acrshort{rne} & & & \SetCell[c=3]{c} Orig $\to$ All-Zero & & \\
\cmidrule[lr]{4-6} \cmidrule[lr]{7-9}
 & & & Meas.\ (\%) & \SysName{} (pp) & Anchor (pp) & Meas.\ (\%) & \SysName{} (pp) & Anchor (pp) \\
\midrule
  3090~Ti & 250 & 72 & 3.66 & $-$1.07 & $-$1.38 & 32.32 & $-$5.21 & $-$4.52 \\
  3090~Ti & 280 & 72 & 3.16 & $-$1.81 & +0.05 & 19.60 & $-$4.39 & $-$2.79 \\
  3090~Ti & 320 & 72 & 0.99 & +0.37 & +0.20 & 10.53 & +0.40 & +2.85 \\
  3090~Ti & 380 & 72 & 0.72 & +0.41 & +0.45 & 4.85 & $-$0.93 & +1.33 \\
  3090~Ti & 450 & 72 & 0.47 & $-$0.47 & $-$0.33 & 0.69 & $-$0.69 & $-$0.56 \\
\midrule
  4090 & 200 & 72 & 3.65 & $-$0.20 & $-$0.10 & 38.69 & +6.37 & +0.51 \\
  4090 & 250 & 72 & 2.10 & +0.80 & $-$0.79 & 18.59 & +4.82 & $-$2.44 \\
  4090 & 300 & 72 & 1.31 & $-$0.19 & $-$0.17 & 12.89 & +0.32 & $-$4.13 \\
  4090 & 350 & 72 & 0.81 & +0.36 & $-$0.05 & 5.97 & +1.18 & $-$2.69 \\
  4090 & 450 & 72 & 0.04 & +0.59 & $-$0.04 & 0.55 & +0.11 & $-$0.55 \\
\midrule
  5090 & 400 & 72 & 1.58 & $-$0.20 & $-$0.14 & 18.00 & $-$2.48 & $-$3.14 \\
  5090 & 450 & 72 & 1.36 & +0.04 & +0.01 & 13.38 & $-$1.77 & $-$3.98 \\
  5090 & 500 & 72 & 1.31 & $-$0.11 & $-$0.44 & 9.37 & $-$2.09 & $-$4.57 \\
  5090 & 575 & 72 & 1.02 & $-$0.33 & $-$0.42 & 5.18 & $-$1.76 & $-$2.55 \\
\bottomrule
\end{tblr}
\end{table}

%% file: tables/tab_pnr_45nm.tex
\begin{table}[t]
\centering
\caption{Routed 45 nm power (mW), area change (\%), buffer/gate counts, and frequency (MHz), with zero-delay (Zero-d.) totals at $q=0$, component breakdowns at $q=6$, and downstream $q=0$ on RNE-fed rows.}
\label{tab:pnr-45nm}
\begin{tblr}{
  width = \linewidth, colspec = {X[l] r r r r r r r r r r},
  colsep = 3.2pt,
  rowsep = 0.9pt,
  row{1} = {font=\footnotesize\bfseries},
  rows = {font=\footnotesize},
}
\toprule
Design & Area & CTS/ICG & Fmax & Zero-d. & $q=0$ & $q=4$ & $q=6$ & Clk & Seq & Comb \\
\midrule
Baseline FDPA & 0.00 & 228/0 & 263.6 & 14.36 & 24.74 & 24.74 & 24.74 & 1.39 & 3.22 & 20.13 \\
Baseline FDPA (RNE-fed) & 0.00 & 228/0 & 263.6 & 14.36 & 24.74 & 23.22 & 21.38 & 1.39 & 3.01 & 16.99 \\
Zero-Skip ICG & 0.65 & 68/109 & 263.1 & 14.26 & 24.64 & 24.64 & 24.64 & 1.28 & 3.22 & 20.14 \\
Operand Mux-Hold & 4.52 & 239/0 & 261.0 & 14.62 & 25.77 & 25.77 & 25.77 & 1.42 & 3.25 & 21.10 \\
Static Mantissa Gate & 0.51 & 238/0 & 261.8 & 14.31 & 24.78 & 23.68 & 21.47 & 1.34 & 3.02 & 17.12 \\
Static Mantissa ICG & 0.99 & 64/111 & 261.4 & 14.33 & 24.66 & 23.57 & 21.33 & 1.29 & 3.03 & 17.01 \\
Static ICG (RNE-fed) & 0.99 & 64/111 & 261.4 & 14.33 & 24.66 & 23.09 & 21.23 & 1.29 & 3.04 & 16.90 \\
Per-Channel RNE & 9.16 & 242/0 & 260.5 & 15.27 & 26.87 & 25.70 & 23.93 & 1.46 & 3.04 & 19.43 \\
Dynamic Comp. Gating & 4.86 & 62/92 & 254.0 & 14.70 & 27.15 & 27.93 & 28.16 & 1.24 & 3.44 & 23.48 \\
\midrule
Col-RNE Front-End (L=16)$^{\dagger}$ & 0.83 & 62/0 & 639.5 & 1.81 & 1.82 & 1.94 & 1.90 & 0.31 & 0.53 & 1.07 \\
\midrule
Col-RNE + Static ICG (M=16) & 1.82 & --- & --- & 14.44 & 24.77 & 23.21 & 21.35 & 1.31 & 3.07 & 16.97 \\
Col-RNE + Static ICG (M=4) & 4.33 & --- & --- & 14.78 & 25.11 & 23.57 & 21.70 & 1.36 & 3.17 & 17.17 \\
\bottomrule
\end{tblr}
\par\raggedright\footnotesize $^{\dagger}$Area is the per-channel increment at $M=16$ (+0.83\%). Power covers all 16 lanes of one front-end (1.90 mW at $q=6$).
\end{table}

%% file: tables/tab_qwen_accuracy.tex
\begin{table}[t]
\centering
\caption{WikiText-2 quality over \MetricQwenEvalTargets{} targets using $q=4/6$ for mixed FP16 and $q=3/4$ for mixed BF16, with exact FP16 lookup tables for the \acrshort{rtl} rows.}
\label{tab:qwen-accuracy}
\begin{tblr}{
  width = \linewidth, colspec = {l X[l] c r r r r},
  colsep = 5pt,
  rowsep = 0.85pt,
  row{1} = {font=\footnotesize\bfseries},
  rows = {font=\footnotesize},
}
\toprule
Fmt. & Policy & Operands & $\Delta$\acrshort{ppl} & Top-1 (\%) & Top-5 (\%) & \acrshort{kl} (nat/tok) \\
\midrule
  FP16 & Uniform Cut-4 & B & $-$0.0082 & 99.324 & 100.000 & $2.59\!\times\!10^{-4}$ \\
  FP16 & Uniform RNE-4 & B & $-$0.0050 & 99.428 & 100.000 & $1.33\!\times\!10^{-4}$ \\
  FP16 & Uniform Cut-6 & B & +0.0252 & 96.410 & 99.997 & $6.10\!\times\!10^{-3}$ \\
  FP16 & Uniform RNE-6 & B & $-$0.0210 & 98.227 & 100.000 & $1.30\!\times\!10^{-3}$ \\
  BF16 & Uniform Cut-3 & B & +0.0267 & 95.979 & 99.997 & $6.85\!\times\!10^{-3}$ \\
  BF16 & Uniform RNE-3 & B & $-$0.0158 & 97.759 & 100.000 & $2.12\!\times\!10^{-3}$ \\
  BF16 & Uniform Cut-4 & B & +0.1607 & 92.741 & 99.875 & $2.53\!\times\!10^{-2}$ \\
  BF16 & Uniform RNE-4 & B & +0.0401 & 96.294 & 99.997 & $5.26\!\times\!10^{-3}$ \\
\midrule
  FP16 & Uniform Cut-4 & A+B & $-$0.0059 & 98.572 & 100.000 & $1.20\!\times\!10^{-3}$ \\
  FP16 & Uniform RNE-4 & A+B & $-$0.0072 & 99.245 & 100.000 & $2.42\!\times\!10^{-4}$ \\
  FP16 & Uniform Cut-6 & A+B & +0.1291 & 93.524 & 99.908 & $2.18\!\times\!10^{-2}$ \\
  FP16 & Uniform RNE-6 & A+B & $-$0.0015 & 97.273 & 100.000 & $2.88\!\times\!10^{-3}$ \\
\midrule
  FP16 & Layer-Mixed (4/6) Cut & B & $-$0.0976 & 96.352 & 99.994 & $5.24\!\times\!10^{-3}$ \\
  FP16 & \textbf{Layer-Mixed (4/6) RNE} & B & +0.0122 & 98.749 & 100.000 & $6.10\!\times\!10^{-4}$ \\
\midrule
  BF16 & Uniform Cut-4 & A+B & +0.7049 & 88.084 & 99.437 & $7.84\!\times\!10^{-2}$ \\
  BF16 & Uniform RNE-4 & A+B & +0.0767 & 94.551 & 99.972 & $1.11\!\times\!10^{-2}$ \\
\midrule
  BF16 & Layer-Mixed (3/4) Cut & B & $-$0.0487 & 93.297 & 99.930 & $1.85\!\times\!10^{-2}$ \\
  BF16 & \textbf{Layer-Mixed (3/4) RNE} & B & $-$0.0044 & 96.994 & 99.994 & $3.91\!\times\!10^{-3}$ \\
\midrule
FP16 & RTL front-end RNE-4 & B & $-$0.0045 & 99.443 & 100.000 & $1.32\!\times\!10^{-4}$ \\
FP16 & RTL front-end RNE-6 & B & $-$0.0205 & 98.202 & 100.000 & $1.31\!\times\!10^{-3}$ \\
FP16 & RTL front-end Layer-Mixed (4/6) & B & +0.0116 & 98.752 & 100.000 & $6.11\!\times\!10^{-4}$ \\
FP16 & RTL front-end RNE-4 & A+B & $-$0.0044 & 99.309 & 100.000 & $2.35\!\times\!10^{-4}$ \\
FP16 & RTL front-end RNE-6 & A+B & +0.0119 & 97.306 & 99.994 & $2.97\!\times\!10^{-3}$ \\
FP16 & RTL combined RNE-6 & B & $-$0.0208 & 98.223 & 100.000 & $1.31\!\times\!10^{-3}$ \\
FP16 & RTL combined Layer-Mixed (4/6) & B & +0.0118 & 98.743 & 100.000 & $6.12\!\times\!10^{-4}$ \\
\bottomrule
\end{tblr}
\par\raggedright\footnotesize
Native FP16/BF16 baseline PPLs are \MetricQwenFpFullBaseline{}/\MetricQwenBfFullBaseline{} for uniform B (batch 8) and \MetricQwenFpAbBaseline{}/\MetricQwenBfAbBaseline{} for A+B and layer-mixed policies (batch 4). RTL uses the latter FP16 baseline.
\end{table}

%% file: tables/tab_codesign_system.tex
\begin{table}[t]
\centering
\caption{Conditional tight-cap speedup projections (\%) per \acrshort{gpu} at 250/200/400 W spanning FDPA-only to Full-TC scaling at $\Fstatic=0.10$, alongside percentage area increments.}
\label{tab:codesign-system}
\begin{tblr}{
  width = \linewidth, colspec = {X[l] r r r r r r r r r},
  colsep = 2.4pt,
  rowsep = 0.9pt,
  row{1-2} = {font=\footnotesize\bfseries},
  rows = {font=\footnotesize},
}
\toprule
Scheme & Circuit $q$ & Bus $q$ & Area & \SetCell[c=3]{c} Shunt Blind & & & \SetCell[c=3]{c} Shunt-Anchor & & \\
 & & & & 3090~Ti & 4090 & 5090 & 3090~Ti & 4090 & 5090 \\
\midrule
\SetCell[c=10]{l}\textit{FP16 matched ($n=4$)} & & & & & & & & & \\
Offline RNE & --- & 6 & 0.00 & 2.94 & 3.45 & 1.89 & 2.15 & 3.56 & 2.08 \\
Static ICG & 4 & raw & 0.99 & 0.81--1.45 & 1.40--2.23 & 0.46--0.81 & 0.55--0.95 & 1.44--2.30 & 0.49--0.87 \\
Static ICG & 6 & raw & 0.99 & 2.35--3.99 & 4.24--6.83 & 1.36--2.43 & 1.70--2.93 & 4.38--7.06 & 1.47--2.64 \\
Offline RNE + Static ICG & 6 & 6 & 0.99 & 2.65--4.42 & 4.97--7.67 & 2.21--3.37 & 1.92--3.20 & 5.13--7.93 & 2.44--3.72 \\
Col-RNE + Static ICG & 4/6 & raw & 1.82 & 1.83--2.95 & 3.13--5.03 & 1.01--1.81 & 1.23--2.15 & 3.23--5.19 & 1.10--1.96 \\
Col-RNE + Static ICG & 6 & raw & 1.82 & 2.30--3.93 & 4.19--6.77 & 1.35--2.42 & 1.66--2.89 & 4.33--6.99 & 1.46--2.62 \\
\SetCell[c=10]{l}\textit{FP16 + BF16, cross-format transfer ($n=8$)} & & & & & & & & & \\
Offline RNE & --- & 6/3 & 0.00 & 2.59 & 3.45 & 1.38 & 2.27 & 3.55 & 1.44 \\
Static ICG & 4 & raw & 0.99 & 1.02--1.34 & 1.39--2.23 & 0.46--0.81 & 0.56--0.97 & 1.40--2.26 & 0.49--0.89 \\
Static ICG & 6 & raw & 0.99 & 2.05--3.23 & 4.21--6.83 & 1.37--2.45 & 1.74--3.00 & 4.24--6.92 & 1.47--2.68 \\
Offline RNE + Static ICG & 6 & 6/3 & 0.99 & 2.33--3.66 & 4.85--7.63 & 1.82--3.18 & 1.96--3.27 & 4.95--7.75 & 1.88--3.27 \\
Col-RNE + Static ICG & 4/6 & raw & 1.82 & 1.56--2.53 & 3.10--5.03 & 1.02--1.83 & 1.26--2.20 & 3.12--5.09 & 1.10--2.00 \\
Col-RNE + Static ICG & 6 & raw & 1.82 & 2.00--3.17 & 4.16--6.77 & 1.36--2.44 & 1.70--2.96 & 4.19--6.86 & 1.46--2.67 \\
\bottomrule
\end{tblr}
\vspace{2pt}
\par\raggedright\footnotesize
Cross-format rows apply FP16 circuit ratios to BF16 projections, where bus $6/3$ denotes FP16 $q=6$ and BF16 $q=3$; Static \acrshort{icg} alone masks raw $B$, whereas both RNE + Static \acrshort{icg} designs pre-round at $q$ with $q_{\rm down}=0$ and $M=16$ column sharing.
\end{table}

%% file: sections/07-related-work.tex
\section{Related Work}
\label{sec:related}

\paragraph{Board power and frequency.}
AccelWattch~\cite{Kandiah2021} and Antepara et al.~\cite{Antepara2025} attribute energy to hardware units, while G-Power~\cite{Zhang2026}, EnergAIzer~\cite{Lee2026}, and Wattchmen~\cite{Tran2026} extend event- and utilization-based models across diverse workloads and \acrshort{gpu} devices.
Because these frameworks estimate changes in instruction and transaction counts rather than bit-level transitions within a fixed kernel, \cref{tab:related_work} separates event-count coverage from sensitivity to operand values.

\input{tables/tab_related_work}

Joule is FLOP~\cite{Liu2026} couples event counts and data locality to locked voltage--frequency curves under target input distributions, while PinBeat~\cite{Wu2026PinBeat} and WattDelta~\cite{Huang2026WattDelta} compare alternative execution plans that vary occupancy, reuse, and arithmetic demand.
\SysName{} holds the execution plan fixed and predicts operand-driven clock shifts from synthetic calibration alone, complementing schedule selection whenever compute saturates the board limit; by contrast, Ma et al.~\cite{Ma2026} show substantial unused power headroom during memory-bound small-batch decode, where reducing arithmetic switching alone leaves throughput unchanged.

\paragraph{Value-dependent switching.}
Bhalachandra et al.~\cite{Bhalachandra2022} and Gregersen et al.~\cite{Gregersen2024} document how input entropy, bit agreement, and sparsity alter matrix-multiplication power, Hot Pixels~\cite{Taneja2023} links data-dependent power to frequency modulation, and ZYFA~\cite{Anthony2026} measures operand-dependent FP8 matrix clocks on AMD CDNA4.
At the accelerator level, Li et al.~\cite{Li2021} minimize consecutive operand Hamming distance and HALO~\cite{Juneja2026} selects weight encodings to ease critical-path delay.
Our co-design complements low-bit quantization by preserving native FP16/BF16 formats and kernels while modeling both memory-bus transitions and internal array glitches.

\paragraph{Numerical behavior.}
FPRev~\cite{Xie2025FPRev} infers floating-point accumulation order, MMA-Sim~\cite{Xie2026} formalizes unnormalized exponent alignment and truncated reduction, and both MMAscope~\cite{Yu2026,Yu2026Code} and Khattak and Mikaitis~\cite{Khattak2026} characterize multi-generation fusion widths and rounding modes.
\SysName{} builds directly on these numerical models to identify which bits survive alignment and then learns their switching costs from independent synthetic power measurements.

%% file: tables/tab_related_work.tex
\begin{table}[t]
\centering
\caption{Scope of prior work, where \checkmark{} indicates coverage, $\sim$ partial coverage, $\times$ outside scope, and n/r unreported.}
\label{tab:related_work}
\footnotesize
\setlength{\tabcolsep}{0pt}
\begin{tblr}{
  width = \linewidth,
  colspec = {X[2.05,l] X[1.55,l] X[0.85,c] X[0.95,c] X[1.15,c] X[0.95,c]},
  rowsep = 0.8pt,
  colsep = 2.6pt,
  cells = {valign=m},
  row{1} = {font=\bfseries, valign=b},
}
\toprule
Work & Primary Scope & Operand-Bit Aware & Blind Cap Solver & Multi-Gen Silicon & Post-Route HW Co-Design \\
\midrule
\SetCell[c=6]{l,font=\itshape\footnotesize} \acrshort{gpu} Power and Energy Modeling Frameworks \\
AccelWattch~\cite{Kandiah2021} & Full-\acrshort{gpu} kernel power & $\times$ & $\times$ & 1 gen (GV100) & $\times$ \\
Antepara et al.~\cite{Antepara2025} & App.\ energy attribution & n/r & $\times$ & 4 gens$^{\dagger}$ & $\times$ \\
G-Power~\cite{Zhang2026} & Full-\acrshort{gpu} power (28 events) & $\times$ & $\times$ & 4 SKUs (2 gens) & $\times$ \\
EnergAIzer~\cite{Lee2026} & AI kernel / end-to-end power & $\times$ & $\times$ & 2 SKUs (Ampere)$^{\parallel}$ & $\times$ \\
Wattchmen~\cite{Tran2026} & App.\ energy (event cost) & $\times$ & $\times$ & 3 gens (V/A/H) & $\times$ \\
Joule is FLOP~\cite{Liu2026} & Power-wall kernel energy & $\times$ & $\sim^{\ddagger}$ & 3 SKUs (H/B) & $\times$ \\
\midrule
\SetCell[c=6]{l,font=\itshape\footnotesize} Operand-Dependent Power and Frequency Characterization \\
Bhalachandra et al.~\cite{Bhalachandra2022} & DGEMM input entropy & $\sim$ (meas.) & $\times$ & 1 gen (A100) & $\times$ \\
Gregersen et al.~\cite{Gregersen2024} & \acrshort{gemm}/TC bit variation & $\sim$ (meas.) & $\times$ & 4 SKUs (V/T/A/H) & $\times$ \\
ZYFA~\cite{Anthony2026} & FP8 MFMA clock response & $\sim$ (meas.) & $\times$ & 1 gen (CDNA4) & $\times$ \\
\midrule
\SetCell[c=6]{l,font=\itshape\footnotesize} Tensor Core Bit-Accurate Arithmetic Anatomy \\
MMA-Sim~\cite{Xie2026} & \acrshort{fdpa} bit-exact numerics & $\sim$ (num.) & $\times$ & Multi-gen & $\times$ \\
Khattak \& Mikaitis~\cite{Khattak2026} & Multi-gen TC numerics & $\sim$ (num.) & $\times$ & Multi-gen & $\times$ \\
MMAscope~\cite{Yu2026,Yu2026Code} & Multi-prec.\ numeric probes & $\sim$ (num.)$^{\S}$ & $\times$ & Multi-gen$^{\S}$ & $\times$ \\
\midrule
\textbf{\SysName{} (This work)} & \textbf{TC bit power \& \acrshort{llm}} & \textbf{\checkmark} & \textbf{\checkmark} & {\textbf{3 gens}\\\textbf{(3090~Ti, 4090,}\\\textbf{5090)}} & \textbf{\checkmark~(45\,nm post-route)} \\
\bottomrule
\end{tblr}
\vspace{2pt}
\par\raggedright\footnotesize
$^{\dagger}$Component attribution across four generations; $^{\parallel}$calibrates Ampere SKUs and forecasts Hopper without physical H100 collection; $^{\ddagger}$requires target-distribution calibration; $^{\S}$includes released numerical probes.
\end{table}

%% file: sections/08-conclusion.tex
\section{Discussion, Limitations, and Conclusion}
\label{sec:conclusion}

\paragraph{Measure the slope as well as the offset.}
A power model can achieve low watt error at a single clock yet remain blind to operand transformations when an inflated control coefficient absorbs an average bias, as seen with Counter-Only on Ampere.
Paired power-cap evaluations expose this gap directly, and imposing monotonicity on energy per cycle prevents noisy plateaus from turning small power errors into large frequency errors.

\paragraph{Decouple precision control from per-cycle switching.}
Because conditional cell and interconnect delays generate \MetricPnrQwenGlitchTot{}\% of baseline power on Layer-0 (\SIrange{\MetricPnrNzGlitchLow}{\MetricPnrNzGlitchHigh}{\percent} across four non-zero-accumulator layers) in our routed 45\,nm proxy, per-cycle dynamic comparison increases total power in this pipeline even in lossless mode.
Moving the precision decision out of the inner cycle lets offline pre-rounding deliver most (95.6\%) of the observed dense array power reduction at zero area cost and lets lightweight static clock gating capture residual dense and sparse savings; deeper commercial pipelines can shift transient-activity ratios and enable distribution costs, so any target microarchitecture should re-evaluate this trade-off on its own routed netlist.

\paragraph{Choose where to round.}
For static model weights under a fixed precision policy, rounding before storage lowers both memory-bus and arithmetic-array switching with zero launch overhead, and Static \acrshort{icg} provides modest dense gains plus substantial zero-skipping savings on sparse inputs.
A column-shared rounder instead avoids storing multiple weight copies when precision must adapt across power caps or when operands are transient, with net efficiency governed by broadcast fanout, integrated wire load, and the fraction of board power outside arithmetic.

\paragraph{Scope and next-stage directions.}
This study validates \SysName{} on three consumer NVIDIA \acrshort{gpu}s using synthetic calibration, per-target reference throughput, and isolated projection benchmarks, alongside a standalone 45\,nm FP16 proxy macro and single-model WikiText-2 quality evaluation.
Three concrete boundaries frame our ongoing follow-up work: (1)~same-board randomized-order recaptures with clean duty-cycle control and independent counter logging to eliminate cross-card variance and Ampere's utilization clipping (\MetricAmpereRawUtil{} to 1.0, observed alongside \MetricAmpereFreqRmse{}\,MHz frequency \acrshort{rmse} and \MetricAmpereThroughputMape{}\% throughput \acrshort{mape} despite $\MetricShuntRneErrAmpere$\,pp paired error); (2)~equal-error comparisons between dynamic and static gating \acrshort{rtl} combined with integrated $M=16$ broadcast routing at an advanced technology node; and (3)~end-to-end multi-model prefill and decode latency/energy benchmarks extending bit-level modeling and co-design directly to FP8 and NVFP4 Tensor Cores.

\paragraph{Conclusion.}
Modeling bit-level operand activity predicts how compute-bound matrix kernels respond to a binding power cap, whereas Counter-Only misses 82.4\% of the measured paired median gain across the eight matched projections at 400\,W on RTX~5090.
Offline \acrshort{rne} delivers \SIrange{\MetricSwRneTightLow}{\MetricSwRneTightHigh}{\percent} paired median tight-cap speedups on commercial silicon while reducing Qwen3.5-4B logit divergence by 1.9--8.6$\times$ relative to truncation.
In our routed 45\,nm proxy, pure pre-rounding at $q=6$ cuts dense array power by \MetricPnrRneSixPct{}\% and Static \acrshort{icg} adds incremental dense and sparse savings while avoiding the power penalty of dynamic comparison (\MetricPnrDynGateQwenSix{}\%), projecting \MetricFpMatchedAmpere{}\%, \MetricFpMatchedAda{}\%, and \MetricFpMatchedBlackwell{}\% conditional tight-cap speedups on matched FP16 projections.